\documentclass[longauth]{aa} 

\usepackage{graphicx}
\usepackage{natbib}
\usepackage{placeins}
\bibpunct{(}{)}{;}{a}{}{,} 
\usepackage[varg]{txfonts}
\usepackage{hyperref}
\makeatletter
\DeclareRobustCommand*{\fieldName}[1]{%
	\begingroup\@fieldName\scantokens{\texttt{\small
			{#1}}\noexpand}\endgroup}
\begingroup\lccode`\~=`\_\relax
\lowercase{\endgroup\def\@fieldName{\catcode`\_=\active \let~\_}}

\providecommand{\linktodoct}{https://gea.esac.esa.int/archive/documentation/GDR4}
\providecommand{\linktodoc}[1]{\href{\linktodoct/}{\fieldName{https://gea.esac.esa.int/archive/documentation/GDR4\xspace}}}
\providecommand{\linktospe}{\href{\linktodoct/Data_processing/chap_cu6spe/sec_cu6spe_procsteps/}{Sect.~6.4\xspace}}
\providecommand{\linktoLSF}{\href{\linktodoct//Data_processing/chap_cu6spe/sec_cu6spe_calib/ssec_cu6spe_lsf.html}{Sect.~6.3.4\xspace}}
\providecommand{\linktoDataLink}{\href{\linktodoct/Gaia_archive/chap_archive/}{Chapter~23\xspace}}
\providecommand{\linktoConsolidation}{\href{\linktodoct/Catalogue_consolidation/chap_cu9cva/}{Chapter~18\xspace}}
\providecommand{\linktoAuxParams}{\href{\linktodoct/Data_processing/chap_cu6spe/sec_cu6spe_input/ssec_cu6spe_auxdata.html\#sssec:cu6spe_auxatmparam}{Sect.~6.2.3.2\xspace}}
\providecommand{\linktoScanAngle}{\href{\linktodoct/Data_processing/chap_cu6spe/sec_cu6spe_procsteps/ssec_cu6spe_mta.html\#sssec:cu6spe_scanangle}{Sect.~6.4.9.2\xspace}}
\providecommand{\linktoSTA}{\href{\linktodoct/Data_processing/chap_cu6spe/sec_cu6spe_procsteps/ssec_cu6spe_sta.html}{Sect.~6.4.8\xspace}}
\providecommand{\linktoErrorCorr}{\href{\linktodoct/Data_processing/chap_cu6spe/sec_cu6spe_procsteps/ssec_cu6spe_sta.html\#sssec:cu6spe_rverrorcorrections}{Sect.~6.4.8.7\xspace}}

\providecommand{\linktorvtable}[1]{\href{\linktodoct/Gaia_archive/chap_datamodel/sec_dm_spectroscopy/ssec_dm_#1.html}{\fieldName{#1}\xspace}}
\providecommand{\linktorvtableh}[2]{\href{\linktodoct/Gaia_archive/chap_datamodel/sec_dm_spectroscopy/ssec_dm_#1.html}{\fieldName{#2}\xspace}}
\providecommand{\linktoalltable}[1]{\href{\linktodoct/Gaia_archive/chap_datamodel/sec_dm_all--source_catalogues/ssec_dm_#1.html}{\fieldName{#1}\xspace}}
\providecommand{\linktogaiatable}[1]{\href{\linktodoct/Gaia_archive/chap_datamodel/sec_dm_main_source_catalogue/ssec_dm_#1.html\##1}{\fieldName{#1}\xspace}}

\providecommand{\linktorv}[2]{\href{\linktodoct/Gaia_archive/chap_datamodel/sec_dm_spectroscopy/ssec_dm_#1.html\##1-#2}{\fieldName{#2}\xspace}}
\providecommand{\linktorvh}[3]{\href{\linktodoct/Gaia_archive/chap_datamodel/sec_dm_spectroscopy/ssec_dm_#1.html\##1-#2}{\fieldName{#3}\xspace}}
\providecommand{\linktogaia}[2]{\href{\linktodoct/Gaia_archive/chap_datamodel/sec_dm_main_source_catalogue/ssec_dm_#1.html\##1-#2}{\fieldName{#2}\xspace}}
\providecommand{\linktoall}[2]{\href{\linktodoct/Gaia_archive/chap_datamodel/sec_dm_all--source_catalogues/ssec_dm_#1.html\##1-#2}{\fieldName{#2}\xspace}}

\begin{document}

   \title{\textit{Gaia} Data Release 4}

   \subtitle{Epoch Radial Velocity Spectrometer spectra and radial velocities}

   \author{
	R.~Blomme\inst{\ref{inst:01}}{\corrauth{Ronny.Blomme@oma.be,\\ronnyblomme@gmx.com}}
	\and Y.~Fr\'{e}mat\inst{\ref{inst:01}}
	\and O.~Marchal\inst{\ref{inst:02}}
	\and P.~Sartoretti\inst{\ref{inst:03},\ref{inst:04}}
	\and A.~Guerrier\inst{\ref{inst:05}}
	\and D.~Katz\inst{\ref{inst:04}}
	\and P.~Panuzzo\inst{\ref{inst:03},\ref{inst:04}}
	\and G.~M.~Seabroke\inst{\ref{inst:06}}
	\and K.~Benson\inst{\ref{inst:06}}
	\and R.~Haigron\inst{\ref{inst:03},\ref{inst:04}}
	\and A.~Lobel\inst{\ref{inst:01}}
	\and M.~Smith\inst{\ref{inst:06}}
	\and S.~Baker\inst{\ref{inst:06}}
	\and A.~Barbier\inst{\ref{inst:05}} 
	\and L.~Casamiquela\inst{\ref{inst:04}}
	\and D.~Chosson\inst{\ref{inst:03},\ref{inst:04}}  
	\and M.~Cropper\inst{\ref{inst:06}} 
	\and Y.~Damerdji\inst{\ref{inst:07},\ref{inst:08},\ref{inst:08b}} 
	\and P.~Di Matteo\inst{\ref{inst:04}}
	\and C.~Dolding\inst{\ref{inst:06}}
	\and E.~Gosset\inst{\ref{inst:08},\ref{inst:09}} 
	\and C.~Hottier\inst{\ref{inst:03}}  
	\and T.~Mazeh\inst{\ref{inst:10}} 
	\and F.~Royer\inst{\ref{inst:04}}
	\and O.~Snaith\inst{\ref{inst:11},\ref{inst:03}}
	\and C.~Soubiran\inst{\ref{inst:12}}
	\and O.~Vanel\inst{\ref{inst:03},\ref{inst:04}}
	\and K.~Weingrill\inst{\ref{inst:13}}
	\and D.~Bashi\inst{\ref{inst:10}} 
	\and N.~Brouillet\inst{\ref{inst:12}}
	\and E.~Caffau\inst{\ref{inst:04}}
	\and L.~Chemin\inst{\ref{inst:02}}
	\and M.~David\inst{\ref{inst:14}}
	\and S.~Faigler\inst{\ref{inst:10}} 
	\and N.~Leclerc\inst{\ref{inst:03},\ref{inst:04}}
	\and F.~Th\'{e}venin\inst{\ref{inst:15}}   
	\and F.~Crifo\inst{\ref{inst:04}} 
	\and H.E.~Huckle\inst{\ref{inst:06}}
	\and G.~Jasniewicz\inst{\ref{inst:16}}
	\and G.~Plum\inst{\ref{inst:03}}
	\and N.~Samaras\inst{\ref{inst:17},\ref{inst:01}}
	\and C.~Turon\inst{\ref{inst:04}}
	\and Y.~Viala\inst{\ref{inst:04}}   
}

   \institute{
	Royal Observatory of Belgium, Ringlaan 3, B-1180 Brussel, Belgium
	\label{inst:01}
	\and Observatoire Astronomique de Strasbourg, Universit\'{e} de Strasbourg, CNRS, UMR 7550, 11 rue de l'Universit\'{e}, 67000 Strasbourg, France
	\label{inst:02}
	\and UNIDIA, Observatoire de Paris, Universit\'e PSL, CNRS, 5 Place Jules Janssen, 92195 Meudon, France
	\label{inst:03}
	\and LIRA, Observatoire de Paris, Universit\'e PSL, Sorbonne Universit\'e, Universit\'e Paris Cit\'e, CY Cergy Paris Universit\'e, CNRS, 5 Place Jules Janssen, 92195 Meudon, France\label{inst:04} 
	\and CNES Centre Spatial de Toulouse, 18 avenue Edouard Belin, 31401 Toulouse Cedex 9, France
	\label{inst:05}
	\and Mullard Space Science Laboratory, University College London, Holmbury St Mary, Dorking, Surrey, RH5 6NT, United Kingdom\label{inst:06}
	\and CRAAG - Centre de Recherche en Astronomie, Astrophysique et G\'{e}ophysique, Route de l'Observatoire, Bp 63 Bouzareah, 16340, Alger, Alg\'{e}rie
	\label{inst:07}
	\and Institut d'Astrophysique et de G\'{e}ophysique, Universit\'{e} de Li\`{e}ge, 19c, All\'{e}e du 6 Ao\^{u}t, 4000 Li\`{e}ge, Belgium
	\label{inst:08}
	\and{Research Center in Applied Mathematics, CRMA. Sidi Abdellah Scientific and Technological Hub, Algeria}
	\label{inst:08b}
	\and F.R.S.-FNRS, Rue d'Egmont 5, 1000 Brussels, Belgium
	\label{inst:09}
	\and School of Physics and Astronomy, Tel Aviv University, Tel Aviv 6997801, Israel\label{inst:10}
	\and Research Software Engineering Group, NUIT, Newcastle University, Newcastle-upon-Tyne, NE1 7RU, UK
	\label{inst:11}
	\and Laboratoire d'astrophysique de Bordeaux, Universit\'{e} de Bordeaux, CNRS, B18N, all{\'e}e Geoffroy Saint-Hilaire, 33615 Pessac, France\label{inst:12}
	\and Leibniz Institute for Astrophysics Potsdam (AIP), An der Sternwarte 16, 14482 Potsdam, Germany
	\label{inst:13}
	\and Universiteit Antwerpen, Onderzoeksgroep Toegepaste Wiskunde, Middelheimlaan 1, 2020 Antwerpen, Belgium
	\label{inst:14}
	\and Universit\'{e} C\^{o}te d'Azur, Observatoire de la C\^{o}te d'Azur, CNRS, Lagrange UMR 7293, CS 34229, 06304, Nice Cedex 4, France
	\label{inst:15}
	\and Laboratoire Univers et Particules de Montpellier, Universit\'{e} Montpellier, CNRS, Place Eug\`{e}ne Bataillon, CC72, 34095 Montpellier Cedex 05, France
	\label{inst:16}
	\and Department of Physics, University of Ottawa, Ottawa, Canada K1N 6N5
	\label{inst:17}
}

   \date{Received <date>; accepted <date>}

 
  \abstract
   {\textit{Gaia} Data Release 4 (DR4) provides, for the first time, the epoch spectra and epoch radial velocities (RVs)
   derived from the Radial Velocity Spectrometer (RVS) instrument on board the \textit{Gaia} satellite.}
   {We describe the specific part of the data processing pipeline that provides these spectra and radial velocities for the archive. We also present the flagging procedure we applied in this work and discuss the large-scale properties of this dataset.
   }
   {The component of the pipeline described here combines the three spectra taken during each transit into a single epoch spectrum.
   	It determines the epoch radial velocity by cross-correlating the observation with a corresponding template spectrum.
   	We analysed the resulting dataset of all epochs in various ways to describe its large-scale properties.
   	This analysis was also used to determine the radial velocities we set as invalid. The reasons for flagging the invalid data have been encoded in the archive.
   }
   {The pipeline produced nearly seven billion epoch spectra, formally up to a  $G_{\rm RVS}$ magnitude of 16, with some of even fainter magnitudes. Most epoch spectra are characterised by a signal-to-noise ratio of S/N < 1. The pipeline also produced over 1.3 billion 
   	epoch radial velocities (up to $G_{\rm RVS}$ magnitude 14). We flagged nearly half of
   	these radial velocities as invalid, but we stress that the \textit{Gaia} DR4 archive contains all the results, namely, both those we judged valid and invalid.
   }
   {The epoch spectra and radial velocities made available in \textit{Gaia} DR4 will provide an important source of information for 
   	many astrophysical applications.
   }

   \maketitle
   \nolinenumbers
%

\section{Introduction}

The main paper describing \textit{Gaia} Data Release 4 (DR4) is \cite{DR4-DPACP-297}
and the archive is described in \cite{DR4-DPACP-209}.
In the \textit{Gaia} Data Processing and Analysis Consortium \citep[][Gracia-Abril et al., in prep]{Gaia-General-23}, 
the Coordination Unit 6 (CU6)
is responsible for the processing of the data from the Radial Velocity Spectrometer (RVS) instrument
\citep[described in][]{Cropper+18}.

The main tasks of CU6 are to extract and calibrate the CCD spectra from the RVS,
determine the radial velocities (RVs) and rotational velocities, and measure the flux
in the waveband covered by the RVS.
Further processing of the RVS data is done in
CU4 (`Object Processing') to find SB1 and SB2 binaries \citep{DR4-DPACP-270, DR4-DPACP-269},
CU7 \cite[`Variability Processing',][]{DR4-DPACP-255}, and
CU8 \cite[`Astrophysical Parameters', ][]{DR4-DPACP-265}.

The overview of the CU6 processing is given in \cite{DR4-DPACP-241},
and many of the technical details are listed in the 
online documentation\footnote{\linktodoc{}}.
The present paper details one part of this processing, namely the determination of the epoch spectra and epoch RVs.
\textit{Gaia} DR4 is the first data release where epoch spectra and RVs are 
published\footnote{Except for 9614 sources for which epoch RVs were published as part
of the \textit{Gaia} Focused Product Release \citep{Gaia+Trabucchi+23}.}.
Based on 66 months of observations, the \textit{Gaia} DR4 archive contains 6\,910\,785\,949 epoch spectra of 296\,037\,326 sources.
Epoch RVs are determined only for the brightest of these sources
(magnitude in the RVS band $G_{\rm RVS} \le 14$), giving 1\,350\,138\,497 results for 40\,528\,415 sources. 
After quality checking (Sect.~\ref{section flagging invalid data}), we consider
696\,260\,959 to be valid results (corresponding to 29\,956\,949 sources). The \textit{Gaia} DR4 archive contains both the valid and invalid RVs.

The present paper is part of a series detailing the CU6 processing of the RVS data.
Its purpose is to present the data reduction that was applied to provide the epoch spectra and RVs. 
We also provide some large-scale properties of the data and 
give the details of the validation that has been applied to these data.

This paper concentrates on the processing of the epoch single-star and single-lined binary (SB1) spectra.
Further analysis of the SB1 binaries is presented in \cite{DR4-DPACP-236} and \cite{DR4-DPACP-270}.
The processing and analysis of the double-lined transits of SB2 binaries is presented in \cite{DR4-DPACP-269}.
Source RVs, which are based on the combination of the transit data, are discussed in \cite{DR4-DPACP-249} and the source spectra in \cite{DR3-DPACP-154}.
The measured magnitudes in the RVS wavelength band are discussed in \citet{DR4-DPACP-241}.
For the brightest stars, projected rotational velocities were also derived \citep{DR4-DPACP-242}.
Spectra with emission lines were processed separately \citep{DR4-DPACP-239}.
Many statistical parameters of the time-series of the RVS data were determined and are discussed in \cite{DR4-DPACP-243}.
Machine-learning was applied to find outliers in RV, as described in \cite{DR4-DPACP-233}.

In Sect.~\ref{section data reduction}, we provide a short summary of the data reduction used to derive the epoch spectra and RVs,
with further details in Appendices~\ref{section epoch spectra} and \ref{section epoch radial velocities}.
Sect.~\ref{section archive data} provides some hints on how to access the RVS epoch data in the \textit{Gaia} DR4 archive.
In Sect.~\ref{section properties epoch spectra}, we discuss the properties of the epoch spectra.
In Sect.~\ref{section flagging invalid data}, we detail the quality checks on the epoch RVs
and the resulting flagging that was applied. In Sect.~\ref{section properties epoch RVs}, we discuss the large-scale properties of the RVs. In Sect.~\ref{section some examples}, we give some examples of possible use cases and in Sect.~\ref{section conclusions}, we present the conclusions.

\begin{table}
	\caption{Number of epoch RVS data in the \textit{Gaia} DR4 archive.}
	\label{table numbers}
	\begin{center}
		\begin{tabular}{@{\hspace*{1.8em}}lrr}
			\hline\hline
			\multicolumn{1}{c}{\rule{0pt}{12pt}Data} & \multicolumn{2}{c}{Number} \\
			 & \multicolumn{1}{c}{of transits} & \multicolumn{1}{c}{of sources} \\
			\hline
\multicolumn{1}{l}{transits} \\
Bright run & 1\,943\,626\,498 & 39\,192\,635 \\
NSS run & 78\,649\,015 & 1\,468\,031 \\
Faint run & 6\,997\,778\,533 & 271\,586\,914 \\
\rule{0pt}{2.5ex}total & 9\,020\,054\,046 & 312\,247\,580 \\
\multicolumn{1}{l}{epoch spectra}\rule{0pt}{2.5ex} & 6\,910\,785\,949 & 296\,037\,326 \\
\multicolumn{1}{l}{radial velocities}\rule{0pt}{2.5ex} \\
single & 1\,349\,351\,185 & 40\,490\,772\\
double & 787\,312 & 37\,643\\
\multicolumn{1}{l}{valid radial velocities}\rule{0pt}{2.5ex} \\
single & 695\,483\,605 & 29\,919\,407\\
double & 777\,354 & 37\,542\\
			\hline
		\end{tabular}
	\end{center}
\tablefoot{Valid single RVs (\linktorvh{rvs_epoch_parameters_single}{radial_velocity}{radial\-_velocity}) are based on \linktorvh{rvs_epoch_parameters_single}{rv_invalid_reason}{rv\-_invalid\-_reason} = 0
	and valid double RVs on \linktorvh{rvs_epoch_parameters_double}{rv_validity_flag_primary}{rv\-_validity\-_flag\-_primary} = true and \linktorv{rvs_epoch_parameters_double}{rv_validity_flag_secondary} = true.
}
\end{table}

\section{Data reduction}
\label{section data reduction}

\subsection{Epoch spectra}

As \textit{Gaia} scans the sky, any given source passes over a row of three RVS CCDs. If an RVS window is assigned to this source, each CCD collects a spectrum with an integration time of $\sim$~4.4~s. The combination of these three CCD observations taken during one transit constitutes the epoch data. The RVS data are processed by the CU6 pipeline, which is detailed in \cite{DR4-DPACP-241}, and in 
\linktospe{} of the online documentation, accompanying DR4 \citep{DR4_documentation_CU6}. The main
steps include the determination of the background flux (due to straylight), the calibration of the instrument, and the application of the calibrations to provide background-subtracted and wavelength-calibrated CCD spectra. This is followed by the determination of the epoch spectra and radial velocities, and, finally, by that of the source spectra and radial velocities.

The part of the CU6 pipeline that delivers the epoch spectra and determines the epoch RVs is the single transit analysis (STA). It runs on one source at a time, processing all its epoch spectra. Immediately after that, multi-transit analysis (MTA) runs on the same source, to provide the source RV and the source spectrum (i.e. the spectrum combined over all transits). For DR4, STA-MTA was used in three different operational runs: a bright run (for stars with $G_{\rm RVS} \le 14$), a faint run ($G_{\rm RVS} > 14$), and a non-single star (NSS) run (for candidate astrometric binaries with $G_{\rm RVS} \le 14$). Here, $G_{\rm RVS}$ refers to the column 
\linktoall{all_source_rvs}{external_apparent_grvs}\footnote{\linktoall{all_source_rvs}{external_apparent_grvs} for most stars is derived from the mean value of the 
	{\it Gaia} Red Photometer (RP) DR3 data,
	using the transformation described in \cite{Sartoretti+23}. When not available, the on-board determined magnitude is used.
	\linktoall{all_source_rvs}{external_apparent_grvs} is a source property and therefore has the same value for all epochs.
	An alternative magnitude is given by \linktorv{rvs_epoch_parameters_single}{grvs_mag}, which is the epoch dependent magnitude
	measured from the RVS fluxes.
}, which is also present in the table \linktogaiatable{gaia_source}. The number of transits and sources that were processed in each of the three runs is listed in Table~\ref{table numbers}.

The CCD spectra are normalised and combined into a single epoch spectrum.
Only this epoch spectrum is available in the archive, the separate CCD spectra are not.
Details of the data reduction of the epoch spectra are given in Appendix~\ref{section epoch spectra}.
Some example spectra are shown in Appendix~\ref{section example spectra}.

\subsection{Epoch radial velocities}
\label{section epoch RVs}

Overall, STA uses three distinct methods to determine the RV of single-lined spectra. 
All three are based on the comparison between the observed spectrum and a template spectrum that is shifted in RV. A fourth module \citep[called \texttt{TodCor},][]{DR4-DPACP-269} is specifically intended to look for double-lined spectra.

To determine the parameters of the synthetic spectrum that provides the best-fitting template, we use 
the stellar parameters that were provided as auxiliary input to the CU6 pipeline. When these are not available, for bright stars the best-fitting template out of a restricted set of 28 templates is chosen, while 
for stars fainter than $G_{\rm RVS}$ magnitude 12, solar values are used. Once the synthetic spectrum is chosen, it is passed through the \texttt{GenerateTemplate} module. This convolves the spectrum with the line-spread function (LSF) appropriate for that CCD, field of view, and time interval
(online documentation, \linktoLSF{}). The module can also convolve the spectrum
with a rotational broadening profile. 

The three methods used to determine the RV (\linktorv{rvs_epoch_parameters_single}{radial_velocity}) and its corresponding uncertainty (\linktorv{rvs_epoch_parameters_single}{radial_velocity_error}) 
of single-lined spectra are:
\begin{itemize}
	\item cross-correlation in direct space (module \texttt{RvDir});
	\item cross-correlation in Fourier space (module \texttt{RvFou});
	\item $\chi^2$ minimisation (module \texttt{RvMdM}).
\end{itemize}
The details of these methods are given in \citet[][Sect. 7.2 to 7.4]{Sartoretti+18}, and their theoretical background is presented in 
\cite{David+14}. The final value of the RV is then obtained by taking the median of the three methods. Only this median value is available in the DR4 archive, the separate results from the three RV methods are not.

The determination of the epoch RVs is limited to stars brighter than $G_{\rm RVS}$ magnitude 14.
The S/N of fainter-star spectra is too low to provide a meaningful epoch RV. However, the transit Fourier cross-correlation functions for these fainter stars are calculated and are then used by MTA to
derive the source RV. 

On the basis of a preliminary dry-run, we found that there is an offset in RV relative to reference RVs, which increases with magnitude. This offset is due to the charge transfer inefficiency (CTI) effect, as explained in \citet[][Sect.~6.1]{Katz+23}. This was corrected by fitting the offset with a polynomial and using that polynomial to shift the CCD spectra in RV. The preliminary run also showed that the RV uncertainties are underestimated when compared to the dispersion of the epoch RVs. A correction to these RV uncertainties was therefore applied (see Appendix~\ref{section rv and rverror corrections}).

Table~\ref{table numbers} lists the number of transits for which a RV was determined and the corresponding number of sources. Details of the determination of the epoch RVs are given in Appendix~\ref{section epoch radial velocities}.

\section{Archive data}
\label{section archive data}

\subsection{Epoch spectra}

The three individual CCD spectra on which the epoch spectra are based are not part of \textit{Gaia} DR4. 
The epoch spectra themselves are available in the \textit{Gaia} DR4 archive in the table \linktorvtable{rvs_epoch_spectrum}. The total number of epoch spectra is
6\,910\,785\,949. Most of these have a very low S/N (see Sect.~\ref{section properties epoch spectra S/N}). 
As most users will want to access only a limited number of these spectra, it is important to make a preliminary selection.
Besides the criteria for the scientific question being addressed, it can also be useful to make a selection based on the quality
of the epoch spectra without having to download all of them.
A (non-exhaustive) list of archive information that can be helpful in making this quality selection is:
\begin{itemize}
	\item Table \linktoalltable{all_source_flags}: the column \linktoall{all_source_flags}{has_epoch_rvs} shows if this source has epoch spectra (when it is non-zero), and gives
	a first indication of their quality. The highest quality (3) corresponds to $G_{\rm RVS} \le 12$, quality 2 is for the 12-14 magnitude range, and quality 1 for
	$G_{\rm RVS} > 14$. Quality 0 means that no spectrum is available.
	\item Table \linktogaiatable{gaia_source}: while this table lists information for the source, it can already give a first indication of the epoch spectra. Column \linktogaia{gaia_source}{rv_invalid_reason} gives the reason why the source RV is considered invalid (if it is not 0)
	and thereby gives an indirect indication of the quality of the epoch spectra.
	\item Table \linktoalltable{all_source_rvs} contains the information of all 312\,247\,580 sources that were processed by CU6, including 243\,419 sources that 
	have epoch radial velocities but are not listed in 
	\linktogaiatable{gaia_source}\footnote{They are not in \linktogaiatable{gaia_source} because the astrometry was  judged to be of insufficiently high quality.
	Their astrometric information can still be found in the \linktoalltable{all_source_astrometry} table which shares the \linktoall{all_source_astrometry}{source_id} field with the one in \linktoalltable{all_source_rvs}.}. 
	No direct information on the epoch spectra is listed in this table; however the columns
	\linktoall{all_source_rvs}{rv_invalid_reason}, \linktoall{all_source_rvs}{vbroad_invalid_reason}, \linktoall{all_source_rvs}{grvs_mag_invalid_reason}, and 
	\linktoall{all_source_rvs}{rv_expected_sig_to_noise} (which all refer to the source
	values) again give an indirect indication of the quality of the epoch spectra.
\end{itemize}

Once a selection is made, the epoch spectra can be accessed through the DataLink
protocol (see online documentation, \linktoDataLink{}). As this may involve a substantial amount of data to be transferred, a further selection can be made
based on other tables that are available through the DataLink protocol:

\begin{itemize}
	\item Table \linktorvtable{rvs_epoch_parameters_single} contains \linktorvh{rvs_epoch_parameters_single}{rv_invalid_reason}{rv\-_invalid\-_reason}, \linktorvh{rvs_epoch_parameters_single}{vbroad_invalid_reason}{vbroad\-_invalid\-_reason}, and
	\linktorvh{rvs_epoch_parameters_single}{grvs_invalid_reason}{grvs\-_invalid\-_reason}: 
	these columns are relevant for the epoch data (and are different from the columns with the same names
	for the source data).
	The table also contains \linktorv{rvs_epoch_parameters_single}{rv_outlier_condition} and \linktorv{rvs_epoch_parameters_single}{outlier_status} which give an indication if an epoch result is
	an outlier in the RV time series. And it also lists
	\linktorv{rvs_epoch_parameters_single}{expected_sig_to_noise} and
	\linktorv{rvs_epoch_parameters_single}{els_probability}\footnote{The field \linktorv{rvs_epoch_parameters_single}{els_probability} gives the probability that there are emission lines 
		in a CCD spectrum. It was determined using a convolutional neural network which was trained on a set of known emission-line stars and a random set of stars that were verified to 
		have no emission. Details of this are given in \cite{DR4-DPACP-239}.}. 
	All these columns can be used as part of the selection of the data.
	\item Table \linktorvtable{rvs_epoch_parameters_double} lists information about epoch spectra that are double-lined. It contains \linktorv{rvs_epoch_parameters_double}{expected_sig_to_noise},
	\linktorv{rvs_epoch_parameters_double}{els_probability}, and validity flags for RV and vbroad for primary and secondary components,
	as well as a validity flag for $G_{\rm RVS}$. All these can be used in the selection of the data.
\end{itemize}

The \linktorvtable{rvs_epoch_parameters_single} and \linktorvtableh{rvs_epoch_parameters_double}{rvs\-_epoch\-_parameters\-_double} tables 
(as well as \linktorvtable{rvs_epoch_spectrum}) contain the time of the epoch observation 
(\linktorv{rvs_epoch_parameters_single}{obs_time_rv}).
For the detailed description of the tables and columns mentioned above, we refer to the online data model description.
The items in the above list should be seen only as hints on how to search for relevant data. Users are strongly encouraged to explore
this rich dataset in their own  way. 

Generally, there are three CCD spectra per epoch. But one or two of these CCD spectra could be missing, for reasons explained
in Sect.~\ref{section excluded CCD spectra}.
The column \linktorv{rvs_epoch_spectrum}{combined_ccds} shows how many CCD spectra were combined.
The reason why a CCD is not included is given in \linktorv{rvs_transit_description}{ccd_invalid_reason}, with further
information in \linktorv{rvs_transit_description}{ccd_status}. 

Even if a CCD spectrum is included, it may have fluxes that are flagged,
because they are saturated, are affected by a cosmic-ray, or are badly deblended. 
In that case, these fluxes are not taken into account in the averaging procedure.
By default, \linktorv{rvs_epoch_spectrum}{combined_ccds} gives the number of CCD spectra that are used in the combination. If, for a given $\lambda_i$ there are strictly less than 
that, we provide the number of CCDs used in  two synchronized arrays (\linktorv{rvs_epoch_spectrum}{index} and 
\linktorv{rvs_epoch_spectrum}{combined_ccd_in_index}). This condensed format reduces the required data storage, as
it only needs to store the information for the usually small number of wavelengths where we have strictly less than the default number of CCDs.
We store the index `$i$' of the wavelength $\lambda_i$ in the array \linktorv{rvs_epoch_spectrum}{index}, and the corresponding number of CCDs in the array 
\linktorv{rvs_epoch_spectrum}{combined_ccd_in_index}.
Finally, when all three CCD fluxes are flagged for a given wavelength $\lambda_i$, the corresponding epoch fluxes and flux errors are set to NaN.

\subsection{Epoch radial velocities}

Even when looking for epoch RV information, it can be interesting to start with the source RV.
The obvious starting points for this are \linktogaiatable{gaia_source} and \linktoalltable{all_source_rvs}.
An important distinction between the two tables is that \linktoalltable{all_source_rvs} contains all the information derived purely from the RVS spectra
as processed by CU6.
The \linktogaiatable{gaia_source} table, on the other hand, contains consolidated information. This means that some of the information derived from 
CU6 may have been superseded by higher-quality information. One example is the source RV
of an SB1 binary, where the result of CU4 may have been preferred, as it is based on the orbital analysis of the RVs, possibly combined with
astrometric information.
The consolidation procedure is described in \linktoConsolidation{} of the online documentation.

Another important distinction is that only valid RVs from \linktoalltable{all_source_rvs} were transferred to \linktogaiatable{gaia_source}.
The flagging of invalid data that CU6 applied is presented in Sect.~\ref{section flagging invalid data}
for the epoch data, and in \cite{DR4-DPACP-241} for the source data.
The valid source RVs can be recognised by \linktoall{all_source_rvs}{rv_invalid_reason} $=0$.
The \linktogaia{gaia_source}{rv_invalid_reason} column is also present in \linktogaiatable{gaia_source}, but
because only a limited number of \linktogaiatable{gaia_source} sources have RVS data, the majority of
\linktogaia{gaia_source}{rv_invalid_reason} in that table is null.

\begin{figure}[t]
	\centering
	\resizebox{\hsize}{!}{\includegraphics[]{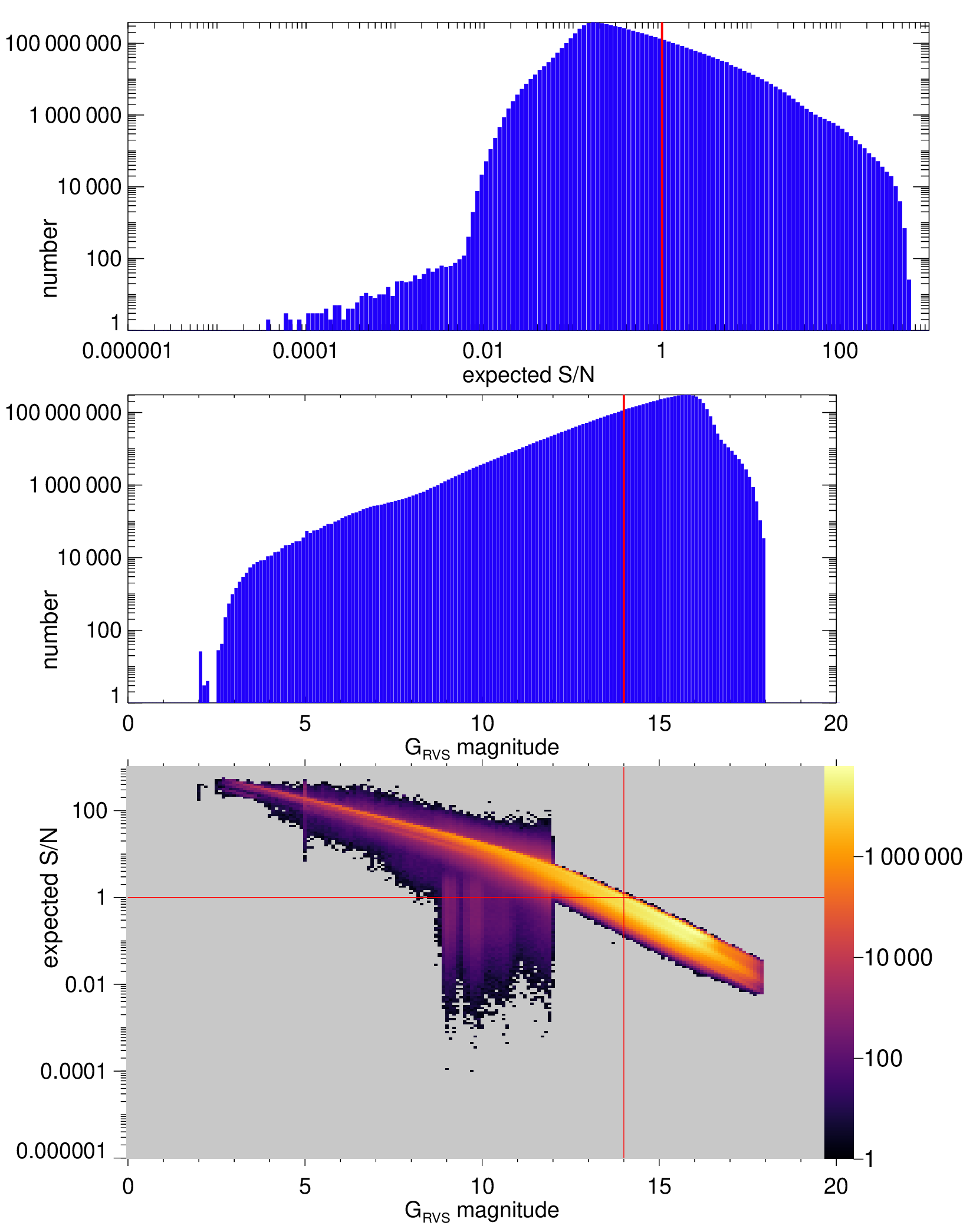}}
	\caption{Histogram of epoch spectra expected S/N (top panel), $G_{\rm RVS}$ (middle panel), and the correlation between the two (bottom panel).
		The bin size is 0.1 in magnitude and 0.05 in $\log$ S/N.
		The vertical red line indicates where S/N $= 1.0$
		and where $G_{\rm RVS}$=14, which is the magnitude beyond which no epoch RVs are determined.}
	\label{fig expected S/N}
\end{figure}

The \linktogaiatable{gaia_source} table also lists the stellar parameters, but these 
are not necessarily the ones used in CU6. Instead, the provenance of the stellar parameters used in CU6
is detailed in the online documentation, \linktoAuxParams{}.
As discussed in Sect.~\ref{section template choice}, these CU6 stellar parameters
are then used to select the synthetic spectrum with parameters as close as possible
to the stellar ones.

The obvious starting point for epoch RV information is to be found in the
\linktoalltable{all_source_flags} table, specifically the column \linktoall{all_source_flags}{has_epoch_rv}.
This has to be joined with a test on \linktoall{all_source_rvs}{external_apparent_grvs} $\le 14$
to find the availability of epoch RVs for this 
source\footnote{See also \url{https://www.cosmos.esa.int/web/gaia/dr4-known-issues\#SpectroscopyFieldHasEpochRV}.}.

An alternative starting point is the table \linktorvtableh{rvs_transit_description}{rvs\-_transit\-_description}, 
which mainly contains quality information about the CCD spectra.
Although the CCD spectra themselves are not part of DR4, the quality indicators listed in this table can be useful to understand
why an epoch spectrum is missing, or of lesser quality.

All other RVS related information needs to be accessed through the DataLink protocol (online documentation, \linktoDataLink{}). 
This means that first a selection of sources or transits
needs to be made, and from that selection the associated RVS information can be retrieved. This information can be any of the tables:
\begin{itemize}
	\item Table \linktorvtable{rvs_epoch_spectrum}
	\item Table \linktorvtable{rvs_epoch_parameters_single}
	\item Table \linktorvtable{rvs_epoch_parameters_double}.
\end{itemize}
Some of the epoch spectra of an assumed SB2 binary (Sect.~\ref{section double-lined}) may not show the double-lined splitting; these single-lined epochs are
in \linktorvtable{rvs_epoch_parameters_single}, not in \linktorvtable{rvs_epoch_parameters_double}.
We refer to the online documentation of the data model for further details.

\begin{figure}[t]
	\centering
	\resizebox{\hsize}{!}{\includegraphics[]{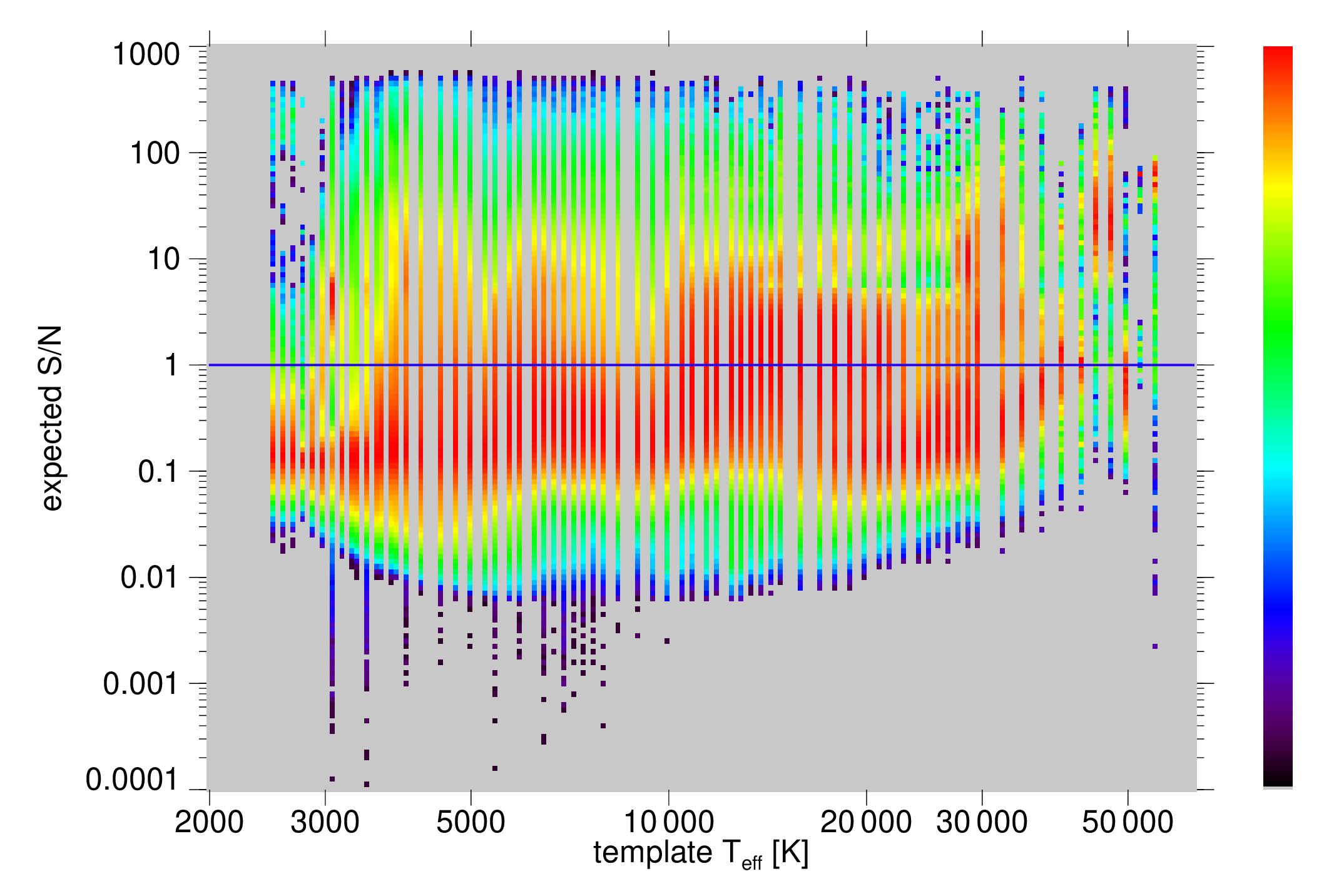}}
	\caption{Distribution of the expected S/N and template $T_\mathrm{eff}$ of the epoch spectra. The template $T_\mathrm{eff}$ values are discretised as they correspond to the stellar parameters of the synthetic spectra we use. 
		The bin size is 0.05 in $\log$ S/N.
		The colour scale is logarithmic. For each bin in $T_\mathrm{eff}$, the colour scale is normalised by the maximum in that bin, so it uses the full range of the scale (hence no labels are set for the colour scale). The horizontal blue line shows S/N $= 1.0$.}
	\label{fig expected S/N Teff}
\end{figure}

\section{Properties of epoch spectra}
\label{section properties epoch spectra}

\subsection{Signal-to-noise ratio}
\label{section properties epoch spectra S/N}

Fig.~\ref{fig expected S/N} shows the histogram of the expected S/N (\linktorvh{rvs_epoch_parameters_single}{expected_sig_to_noise}{expected\-_sig\-_to\-_noise}) 
and $G_{\rm RVS}$ magnitude (\linktoall{all_source_rvs}{external_apparent_grvs}) of the epoch spectra, and their correlation.
The top panel shows that, while there are a substantial number of spectra with S/N $> 100$, the majority have a very low S/N, with the distribution 
peaking around S/N $\approx 0.15$.
The distribution in $G_{\rm RVS}$ magnitude (middle panel) covers the range 2 -- 18, with a peak around magnitude 16. The correlation between the two
quantities (bottom panel) behaves as expected, with some exceptions. First of all, there is a broad range of S/N values at a given magnitude.
This reflects the difference in straylight background against which the different spectra are taken.
Secondly, the jump seen at $G_{\rm RVS} = 12$ is due to the way the expected S/N is calculated. For the brighter stars, the 
median of the measured flux over the RVS band is used.
However, for fainter stars this leads to some epoch spectra having a negative S/N. For $G_{\rm RVS} > 12$, the flux corresponding to the 
\linktoall{all_source_rvs}{external_apparent_grvs} is therefore used (see also data model documentation for 
\linktorv{rvs_epoch_parameters_single}{expected_sig_to_noise} for single-lined spectra and 
\linktorv{rvs_epoch_parameters_double}{expected_sig_to_noise} for the double-lined ones).

Fig.~\ref{fig expected S/N Teff} shows the distribution of S/N values as a function of template $T_\mathrm{eff}$.
There is a slight tendency for cooler stars to have a lower S/N and for hotter stars a higher S/N.
We suspect this marginal effect is related to the way the S/N is calculated. The signal for the S/N is measured by the median flux, and
as cooler stars have more spectral lines and sometimes molecular bands, their median flux is somewhat lower than that of a hotter star. 
The very low values of S/N seen on the figure are due to some transits on very high straylight background. Some gaps at high S/N are also seen,
both at low $T_\mathrm{eff}$ ($<3000$~K) and at high $T_\mathrm{eff}$ ($37\,500 - 40\,000$~K). This is because these temperatures are dominated by main-sequence stars, while
the other temperatures have a considerable contribution from giant or supergiants, which then results in some sources with higher S/N.

\subsection{Number of epoch spectra}

\begin{figure}[ht]
	\centering
	\resizebox{\hsize}{!}{\includegraphics[]{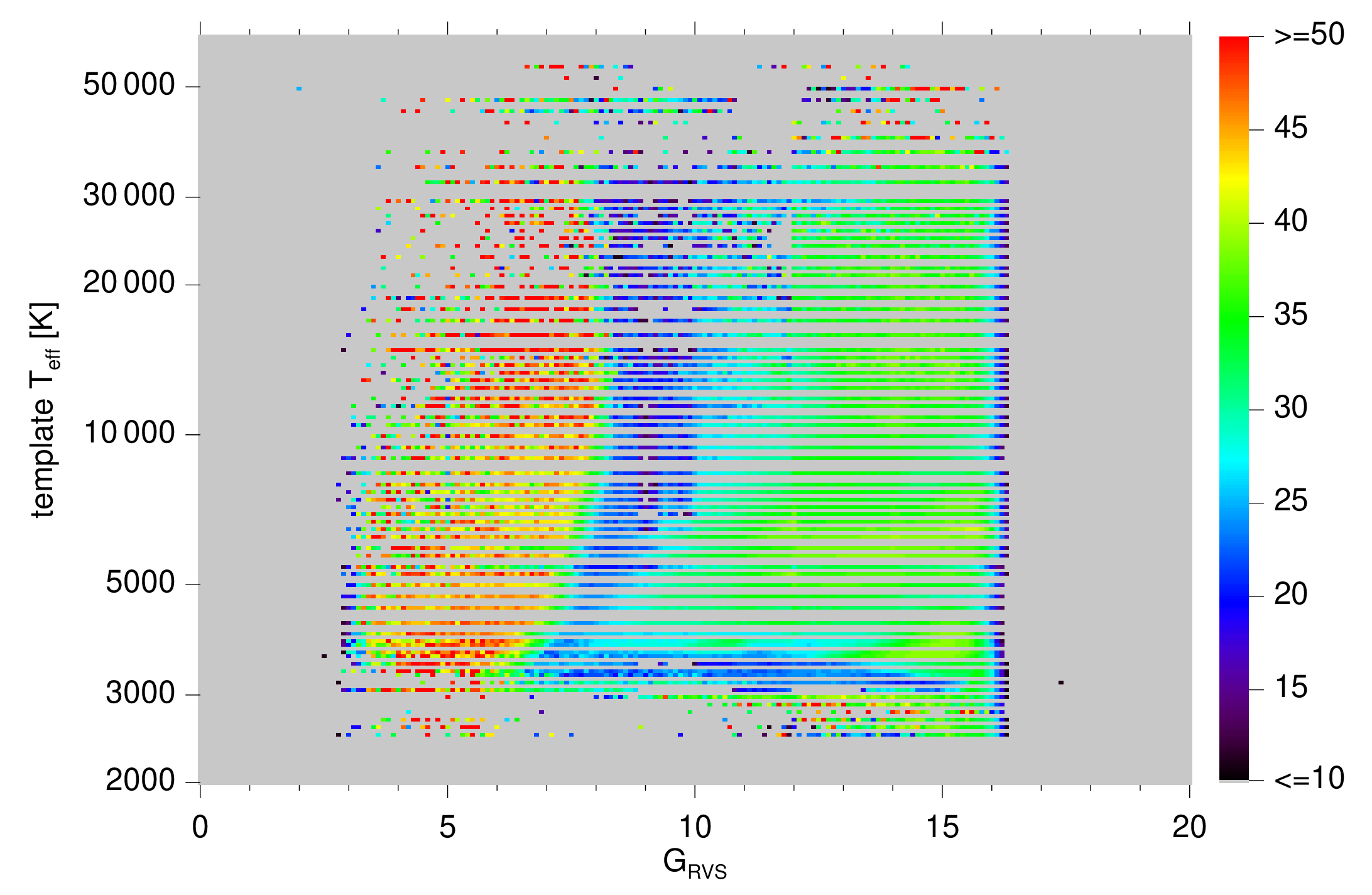}}
	\caption{Distribution of the median number of epoch spectra per source, as a function of $G_{\rm RVS}$ and template $T_\mathrm{eff}$. 
		The bin size is 0.1 in magnitude. The colour scale is linear and for each bin in template $T_\mathrm{eff}$ the range 10 -- 50 is used.}
	\label{fig median number of transits}
\end{figure}

In Fig.~\ref{fig median number of transits}, we show the distribution of the median number of epochs per source, 
as a function of $G_{\rm RVS}$ and template $T_\mathrm{eff}$. The predominant effect comes from the magnitude, with very little influence 
of the effective temperature. 
For a fixed effective temperature, the median number of epochs per source is high for bright stars, then decreases around  $G_{\rm RVS} = 7 - 9$
and then increases again beyond that.
The decrease around $G_{\rm RVS} = 7 - 9$ is due 
to the change from two-dimensional readout windows to one-dimensional 
windows \citep[][their Sect.~5.3]{Katz+23}. The switch between these readouts is set by the on-board RVS magnitude. Because this on-board magnitude
is colour-dependent, it differs from the $G_{\rm RVS}$ magnitude, which explains why there is a $T_\mathrm{eff}$ dependent spread of the effect.

\begin{figure}[ht]
	\resizebox{\hsize}{!}{\includegraphics[]{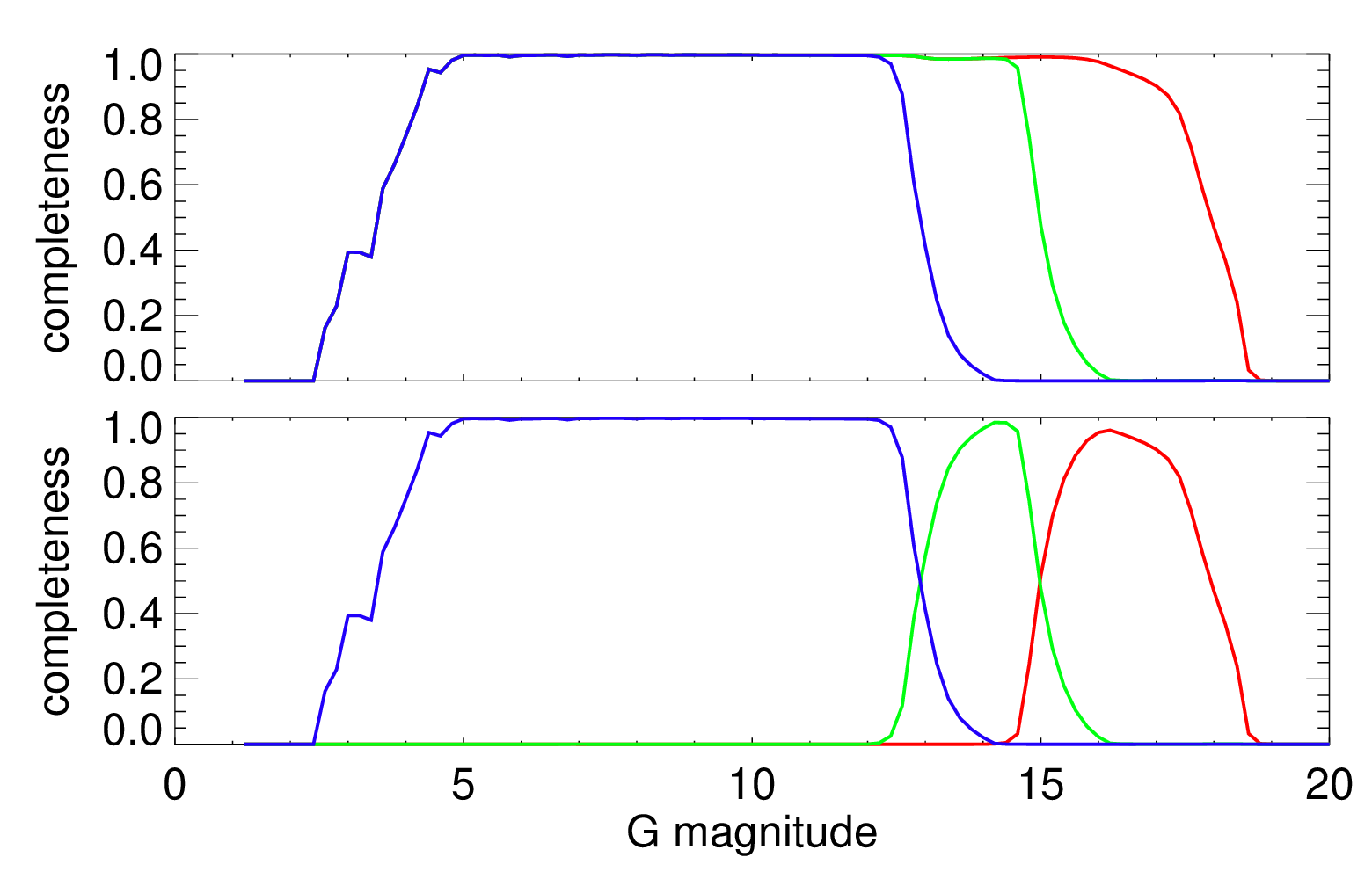}}
	\caption{Completeness of the epoch spectra, measured with respect to \linktogaiatable{gaia_source}. The colours indicate the quality of the spectrum,
		based on \linktoall{all_source_flags}{has_epoch_rvs}. The bottom panel shows the contribution of this quality indicator separately: 1=red, 2=green, 3=blue. 
		The top panel show the cumulative version: 1+2+3=red, 2+3=green, 3=blue.
		This quality indicator is directly related to the \linktoall{all_source_rvs}{external_apparent_grvs}
		range of the sources.  Because the comparison is to the data
	in \linktogaiatable{gaia_source}, the $G$ magnitude is used for the x axis.}
	\label{fig completeness spectra}
\end{figure}

In Fig.~\ref{fig completeness spectra} we show the completeness of the epoch spectra. For each $G$ magnitude bin in the figure,
we select all sources from \linktogaiatable{gaia_source} for that bin and plot the fraction of them that have epoch spectra.
Between $G$ magnitude 5 and 12, the completeness is very close to 1.0 for the highest quality epoch spectra (\linktoall{all_source_flags}{has_epoch_rvs} = 3).
Extending to lesser quality spectra (\linktoall{all_source_flags}{has_epoch_rvs} = 2 and 1), we attain near completeness up to $G$ magnitude 16, followed
by a slow decrease, till we find no more spectra beyond $G$ magnitude 18.
On the bright side of the figure, we are incomplete below $G = 5$.

\subsection{Fluxes}

The epoch spectra can contain fluxes and flux errors that have been set to NaN. In many cases the reason is that the spectra are shifted to put them on the 
barycentric frame, and the wavelength grid for the epoch spectra is chosen to cover all possible values of the barycentric correction.
As a consequence, fluxes from the CCD spectra at the blue or red edge of the grid are not always available, and therefore the epoch spectrum
is assigned NaN for both flux and flux error at these wavelengths.

\begin{figure}[t]
	\resizebox{\hsize}{!}{\includegraphics{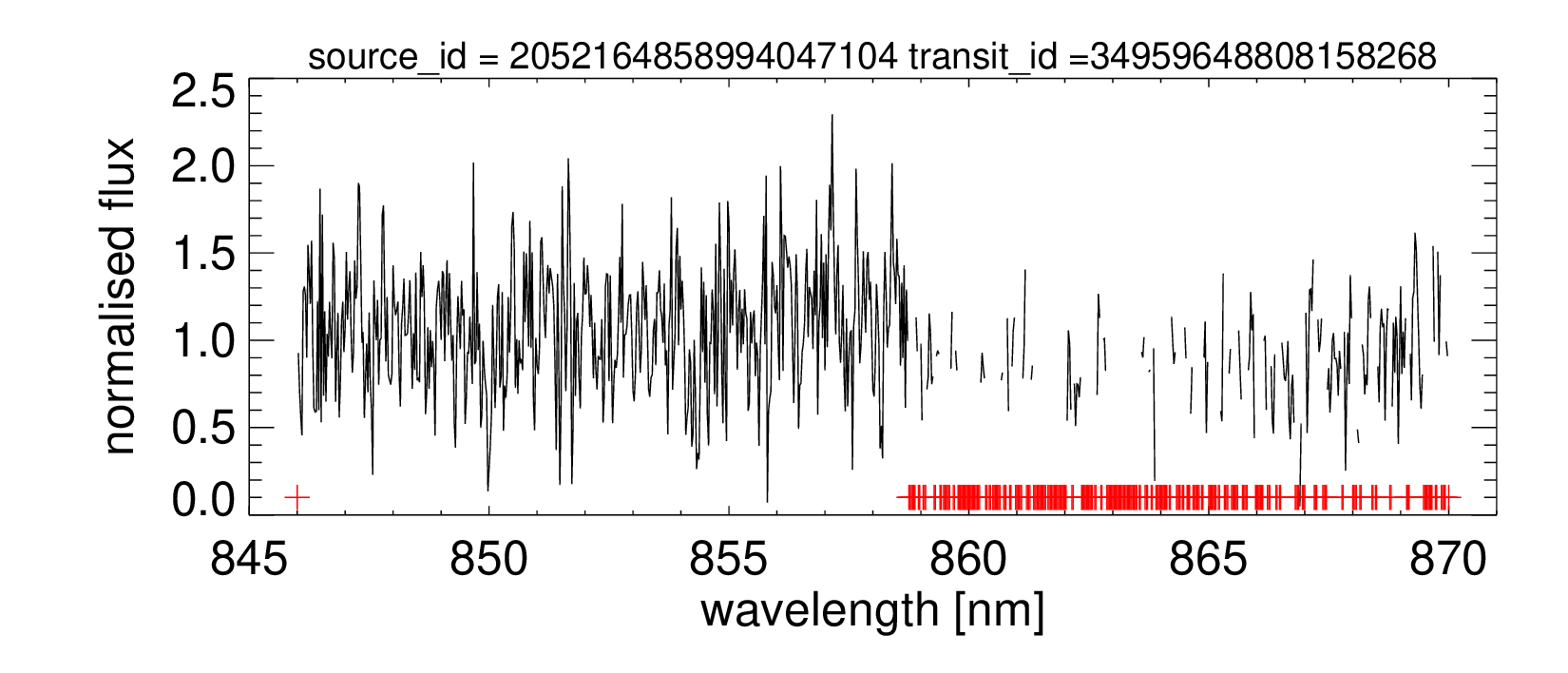}}
	\caption{Example of an epoch spectrum damaged by a large number of NaN fluxes (indicated by the red plus symbols).}
	\label{fig damaged spectrum}
\end{figure}

\begin{figure}[t]
	\resizebox{\hsize}{!}{\includegraphics[]{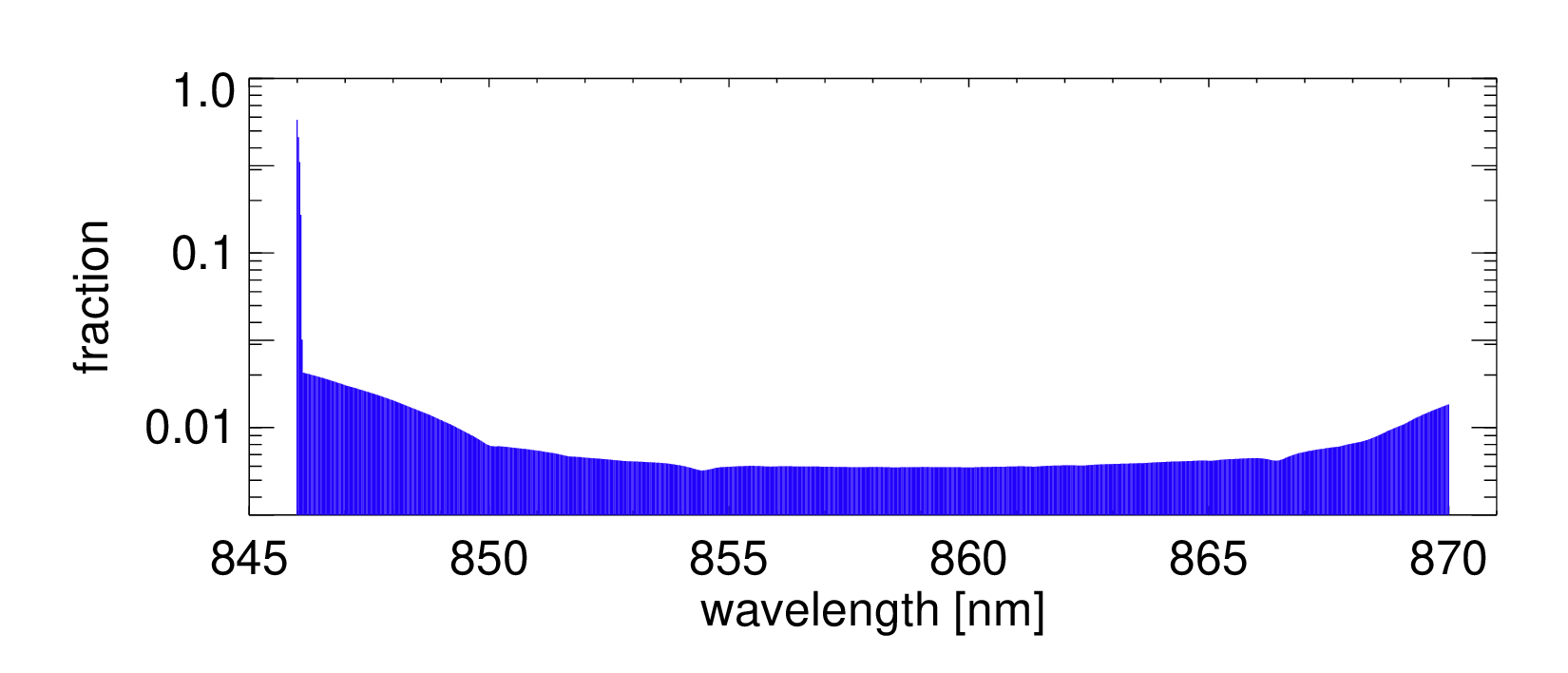}}
	\caption{Distribution of the fraction of fluxes in the epoch spectra that are NaN, as a function of wavelength.}
	\label{fig histogram NaNs}
\end{figure}

Another reason is that the CCD spectra can be affected by cosmic rays, bad deblending, or saturation (or a combination of these), and these fluxes are masked out.
When these masked-out fluxes align in the three CCDs, the epoch spectrum flux (and its error) is set to NaN.
The number of wavelength bins that are affected in this way can be quite high. 
An example of a strongly affected epoch 
spectrum
is shown in Fig. \ref{fig damaged spectrum}. 
The distribution of the fraction of fluxes that are NaN, as a function of wavelength, is shown in Fig.~\ref{fig histogram NaNs}. The spectra are clearly dominated by NaN values at the
	blue edge, with a much smaller increase at the red edge.

We applied a cut-off to the number of masked-out fluxes of each individual CCD spectrum: if there are more than 300 of them, the
CCD spectrum was removed from processing by the pipeline running before STA. Because of the resampling required to align the three CCD spectra, the combination can have an even higher number of fluxes set to NaN. A high number of masked-out fluxes can of course have a detrimental effect on the determination
of the RVs.

The resampling that is used to align the CCD spectra also has an effect on the resolution. A comparison with ground-based
spectra shows that the resolution is 
degraded by $\sim~4$~\%. 
A further effect is the box-car smoothing that was applied to the deblended spectra. The box-car smoothing was applied 
over three wavelength bins for all deblended epoch spectra fainter than $G_{\rm RVS}$ magnitude 14. This also degrades the resolution of the spectrum
in that wavelength range where the deblending was applied. The question of whether box-car smoothing has been applied can be checked with the bit \texttt{isBoxCarDeblended} in \linktorv{rvs_transit_description}{ccd_status}.

\subsection{Normalisation}

\begin{figure}
	\resizebox{\hsize}{!}{\includegraphics{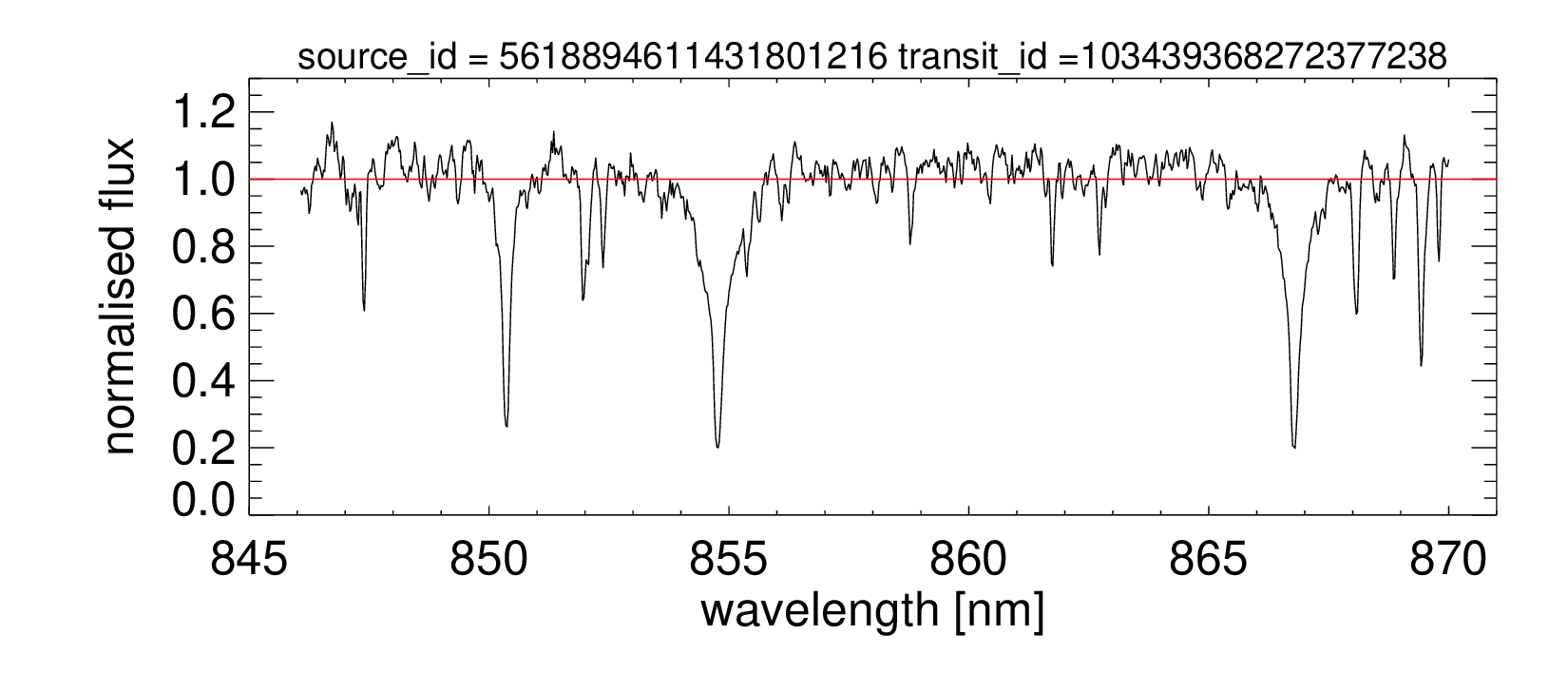}}
	\caption{Normalised epoch spectra can have a continuum that is clearly too low compared to the true continuum, as shown in this example.}
	\label{fig high ctu spectrum}
\end{figure}

As explained in Sect.~\ref{section combining CCD spectra}, the epoch spectra are normalised using a constant function that is set by the median. This simple
approach avoids that we incorrectly alter the shape of the spectrum. While this approach is the best that can
be done for faint sources (which are the majority), for brighter stars this continuum level is clearly too low compared to the true continuum
(see Fig.~\ref{fig high ctu spectrum} for an example). 
The user of the archive data can of course try and apply a more sophisticated determination of the continuum.

In some cases, the median before normalisation is quite small, which artificially increases the fluxes
and flux errors. When the median before normalisation is negative, the spectrum was left unnormalised.

In Sect.~\ref{section normalisation}, we explain that the spectra of hot stars are normalised based on the normalised template. Due to an oversight,
for faint hot stars with only one epoch, the template spectrum was not calculated, and therefore these epoch spectra were not normalised.
The epoch spectra for these stars are therefore missing from the archive.

\subsection{Artefacts}

In the processing, we tried to remove (or at least flag) instrumental artefacts. In view of the amount of data that had to be processed,
it is unavoidable that some artefacts remain. A few examples are shown in Fig.~\ref{fig examples artefacts}.
At least some of these artefacts are due to a nearby source. Because of the slit-less integral-field nature of the RVS instrument,
spectra of nearby stars overlap. In principle, the deblending procedure disentangles the spectra,
but it might fail in some circumstances \citep{DR3-DPACP-154}. Furthermore, a source could be somewhat further away, so that the read-out windows of the 
spectra do not overlap. However, if the source is bright enough it could still influence neighbouring spectra.
Deblended spectra can be recognised by the column \linktorv{rvs_epoch_spectrum}{deblended_ccds}, and spectra contaminated by a bright nearby source
by the \linktorv{rvs_epoch_spectrum}{is_contaminated} flag.

\section{Flagging invalid RV data}
\label{section flagging invalid data}

\begin{figure}
	\resizebox{\hsize}{!}{\includegraphics[]{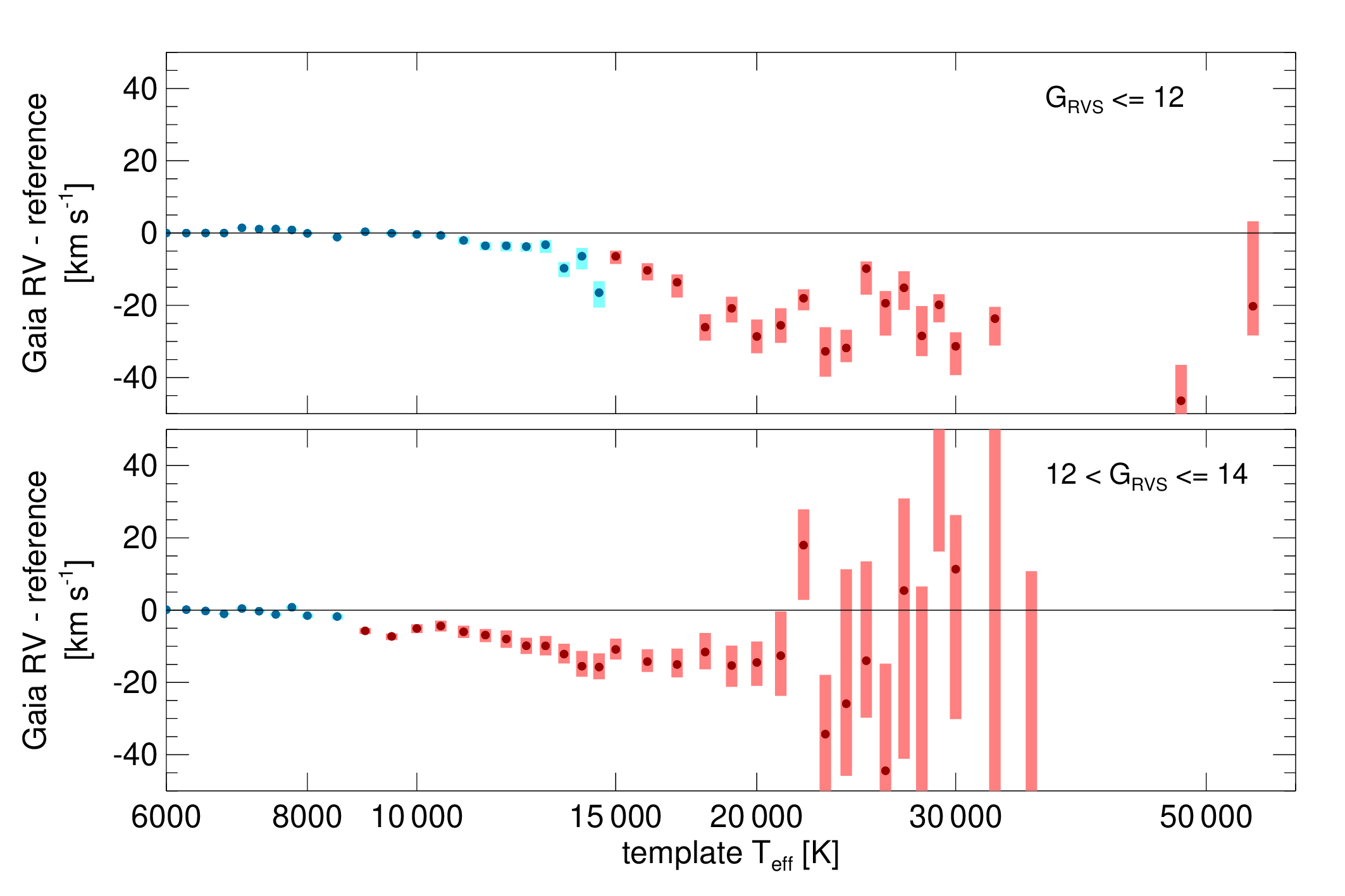}}
	\caption{Difference between the \textit{Gaia} source RV and the reference RV, as a function of the template $T_{\rm eff}$. 
		The top panel shows the data for the brighter
		stars ($G_{\rm RVS} \le 12$), the bottom panel for the fainter stars ($12 < G_{\rm RVS} \le 14$). The blue colour indicates valid data, the red colour
		invalid data (for which bit 1 of \linktorv{rvs_epoch_parameters_single}{rv_invalid_reason} is set).}
	\label{fig hot stars}
\end{figure}

Once the RVs had been calculated, CU6 applied a validation procedure. This procedure is largely based on experience
gained with the previous \textit{Gaia} data releases. A considerable number of RVs
(both source and epoch ones) were flagged as invalid. But we stress that all calculated RVs are part of DR4, also the invalid ones.

Part of the validation procedure works independently on the epoch and the source RVs.
However, in some cases, when a source velocity is invalid, the corresponding epoch velocities are also flagged as invalid.
This latter flagging was not always correctly applied in the case of those potential SB2s that have a mix of single-lined and double-lined epoch spectra. 
The 36\,679 stars\footnote{This number is different from that listed in Table~\ref{table numbers}, because here we exclude the sources
	with only double-lined transits (\linktoall{all_source_rvs}{fraction_double_lined} $=1.0$).}
for which this applies can be found from
$0.0 < $ \linktoall{all_source_rvs}{fraction_double_lined} $ < 1.0$. When using transits from these stars, it is therefore prudent to also consult the
source \linktoall{all_source_rvs}{rv_invalid_reason}.

The column \linktorv{rvs_epoch_parameters_single}{rv_invalid_reason} lists the
reason(s) why an epoch RV is invalid.
These reasons have been encoded as bit values in \linktorv{rvs_epoch_parameters_single}{rv_invalid_reason}; not all possible bit values have been used in the processing.
We now discuss the various
bits that can be set.

\paragraph{Hot star (bit 1 in \linktorv{rvs_epoch_parameters_single}{rv_invalid_reason}).}
As shown in \cite{Blomme+23_DR3}, hot stars show a systematic offset when comparing the \textit{Gaia} RV against reference data.
These reference data include both ground-based RVs, as well as cluster RVs which are based on
previous \textit{Gaia} data releases \citep{LL:OML-012}. 
To counteract this offset, we used the \texttt{ReDetermineApHotStars} module (Sect.~\ref{section template choice}) 
to improve the choice of the template used in CU6, and we normalised the spectra using the template as a reference
(Sect.~\ref{section normalisation}).

We thus managed to considerably reduce the offset up to about $T_{\rm eff}=$ 15\,000 K, but we did not improve it beyond this temperature,
as shown in Fig.~\ref{fig hot stars}. We therefore flagged the source RVs as invalid for stars that have both 
$G_{\rm RVS} \leq$ 12 and template $T_{\rm eff}>$ 14\,500 K. 
For fainter stars the offset is worse and we therefore flagged the RVs for $T_{\rm eff} >$ 8500 K for $G_{\rm RVS} >12$.
For consistency, the epoch RVs were also flagged. As mentioned in the introductory paragraph to this section,
this latter flagging was not applied correctly in the case of assumed SB2s. As a consequence, single-lined epochs belonging to an assumed SB2 were not 
flagged for this bit, even if they fall within the applicable $G_{\rm RVS}$ and $T_{\rm eff}$ range.

\paragraph{Emission (bit 3).} The lack of synthetic spectra with emission lines prevented us from determining
the RV of those epoch spectra that have emission lines.
A template-free approach was also tried, but this gave incorrect results, which were therefore flagged as invalid.
The emission-line epoch spectra can be recognised by
\linktorv{rvs_epoch_parameters_single}{emission_lines}=true.
Additionally, we also set this bit for all epochs of sources 
that have more than 40 \% of their epoch spectra showing one or more emission lines
(i.e. \linktoall{all_source_rvs}{fraction_emission_lines} $ > 0.4 $).
Finally, for a further $\sim$~2700 sources that were identified as emission-line stars in the CU6 post-processing,
we also set this bit for all their epochs.
Contrary to the general principle, for \linktorv{rvs_epoch_parameters_single}{emission_lines}=true epochs, we  not only flagged the result, but we also nulled the RVs themselves.

\paragraph{Too large uncertainty (bit 6).}
The full range of RVs explored by the RV modules is $-1000$ to $ +1000$~$\mathrm{km\,s^{-1}}$.
When the STA pipeline finds an uncertainty of $1000$ $\mathrm{km\,s^{-1}}$ or more, the epoch RV is clearly
not useful, and therefore the RV was set invalid.

\paragraph{Contamination by a bright neighbour (bit 8).}
Deblending takes care of sources that are contaminated by a neighbour when they are close enough on the sky to be 
assigned overlapping windows (Appendix~\ref{section excluded CCD spectra}). When the neighbour is somewhat further
away, the windows do not overlap but a bright enough neighbour can still contaminate the source. We flagged
these cases when the neighbour is bright enough and when the epoch magnitude  of the source is much brighter than
expected from its \linktoall{all_source_rvs}{external_apparent_grvs} (indicating that flux from the contaminating neighbour was
added to the window of the source). The details of the procedure that flags these cases are
given in \cite[][their Sect. 3, Step 13]{DR4-DPACP-241}.

\begin{figure}
	\resizebox{\hsize}{!}{\includegraphics[]{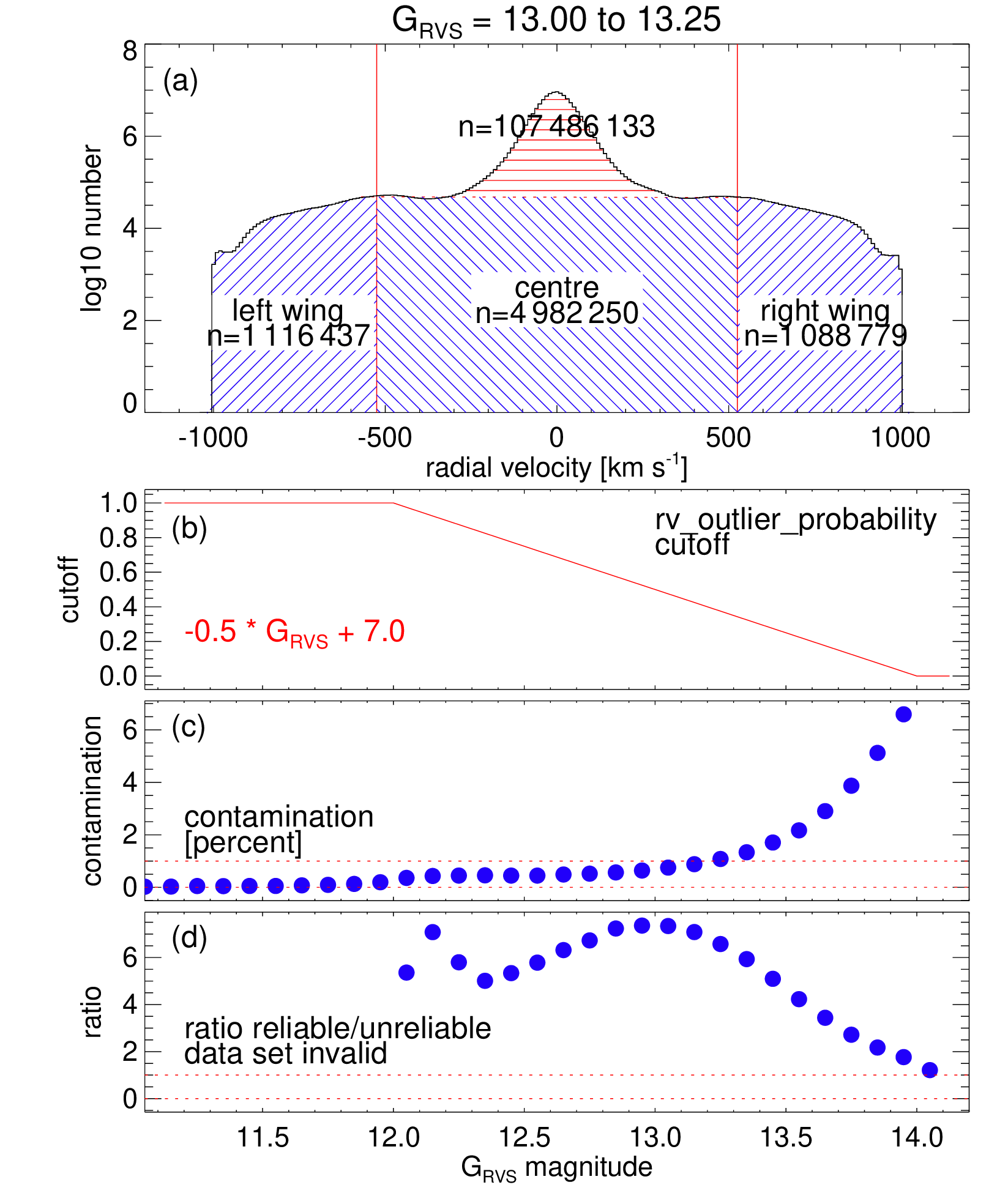}}
	\caption{Flagging outliers. Panel (a) shows the distribution of the RVs within the magnitude bin $G_{\rm RVS} = 13.0 - 13.25$.
		The y axis is on a logarithmic scale. Sources within the left and right wing of the distribution ($|RV| > 525~\mathrm{km\,s^{-1}}$) are assumed to be unreliable. The total number of transits in each of these wings is written in the panel. Additionally, a fraction of the central part of the distribution ($|RV| \le 525~\mathrm{km\,s^{-1}}$) is also assumed to be 
		unreliable. The total number of these transits is written in the panel, as well as the total number that we consider reliable.
		Panel (b) shows the simple piece-wise linear cut-off we applied for the \linktorv{rvs_epoch_parameters_single}{rv_outlier_probability}. Flagging RVs above
		this cut-off still leaves a number of unreliable RVs in the sample. This is shown in panel (c) as the fraction of unreliable RVs left,
		compared to the total number of valid RVs in each magnitude bin. Contrariwise, a number of reliable RVs are also flagged as invalid.
		The ratio of reliable to unreliable data that are set invalid is shown in panel (d). Dashed red lines in panels (c) and (d) indicate the
	values 0 and 1.}
	\label{fig outlier}
\end{figure}

\paragraph{Too high probability of being an outlier (bit 9).}
The procedure we follow here is very similar to the one that is applied for the source RVs \citep{DR4-DPACP-241}. 
When we plot the histogram of epoch RVs, we see that the distribution has extended wings at higher (positive
and negative) RVs. 
As an example, this is shown for the $G_{\rm RVS} = 13.0 - 13.25$ magnitude bin in Fig.~\ref{fig outlier}(a).
As we do not expect many stars with these RVs, we consider them as unreliable. 
These RVs resemble nearly-random numbers drawn from an approximately uniform distribution. We can therefore expect that there are also a number of RVs in the central
part of the distribution that are not reliable. To determine that number, we draw a line across the central part, based on where the wings start to appear.
We add the number of transits below this line to the total number of unreliable transits.
The number of reliable and unreliable transits we have thus determined (per magnitude bin) will now serve as validation data for the flagging
we do on the basis of the outlier probability.

The outlier probability
(\linktorv{rvs_epoch_parameters_single}{rv_outlier_probability}) was determined using machine learning
\cite[as detailed in][]{DR4-DPACP-233}.
Due to computing time constraints, \linktorv{rvs_epoch_parameters_single}{rv_outlier_probability} was determined only for
$G_{\rm RVS} > 11$ and template $T_{\rm eff}$ = 3700 -- 6500~K.
We assumed a piece-wise linear cut-off on the outlier probability (Fig.~\ref{fig outlier}(b)). 
Epoch RVs with an outlier probability above the cut-off were flagged as invalid.
For bright objects, we set the cut-off at 1.0 (i.e. no RVs are flagged), and from $G_{\rm RVS}$ magnitude 12 onwards, we have a cut-off that goes linearly
to 0.0 at $G_{\rm RVS} = 14$. This is consistent with the fact that we do not determine epoch RVs beyond $G_{\rm RVS}$ magnitude 14. With this 
assumed piece-wise linear cut-off we can now see
how the invalid RVs are related to the presumed unreliable ones. 

The choice of the cut-off has to keep a balance between setting invalid enough unreliable data and keeping as valid enough reliable data.
One metric for this is the fraction of the valid data that is contaminated by unreliable values.
This is shown in the contamination plot in Fig.~\ref{fig outlier}(c). We managed to keep the contamination below 1 \% up to
$G_{\rm RVS}=13.2$. Beyond that, the contamination fraction quickly increases, up to $\sim$~7 \% towards $G_{\rm RVS} = 14.0$.

Another metric is to see the number of reliable data that are flagged. Fig.~\ref{fig outlier}(d) shows that for every
unreliable value that was set invalid, $\sim$~6 reliable values were flagged as well. This ratio starts to improve for sources fainter than 
$G_{\rm RVS}$ magnitude 13.2.
The ratio is also large around $G_{\rm RVS} \approx 12.2$, but in that case the fraction of transits set invalid is still small compared to the 
total number of valid transits. This changes at fainter magnitudes where most of the reliable transits were flagged as invalid.

We also used the \linktorv{rvs_epoch_parameters_single}{rv_outlier_condition} to see if flagging on that value could invalidate unreliable data.
We set the bit to true when \linktorv{rvs_epoch_parameters_single}{rv_outlier_condition} $\ge 0.76$: this invalidates a number of high-RV
data, which we indeed consider to be unreliable. Based on \linktorv{rvs_epoch_parameters_single}{rv_outlier_condition} $\ge 0.76$, almost no data at low velocities (between $-500$ to $ +500$~$\mathrm{km\,s^{-1}}$) were flagged.
Our cut-off of 0.76 is higher than the 0.7 value used in \cite{DR4-DPACP-243}, as we focus here on flagging high-velocity outliers, and we
found that values below 0.76 did not flag many of these.

\begin{figure}
	\resizebox{\hsize}{!}{\includegraphics[]{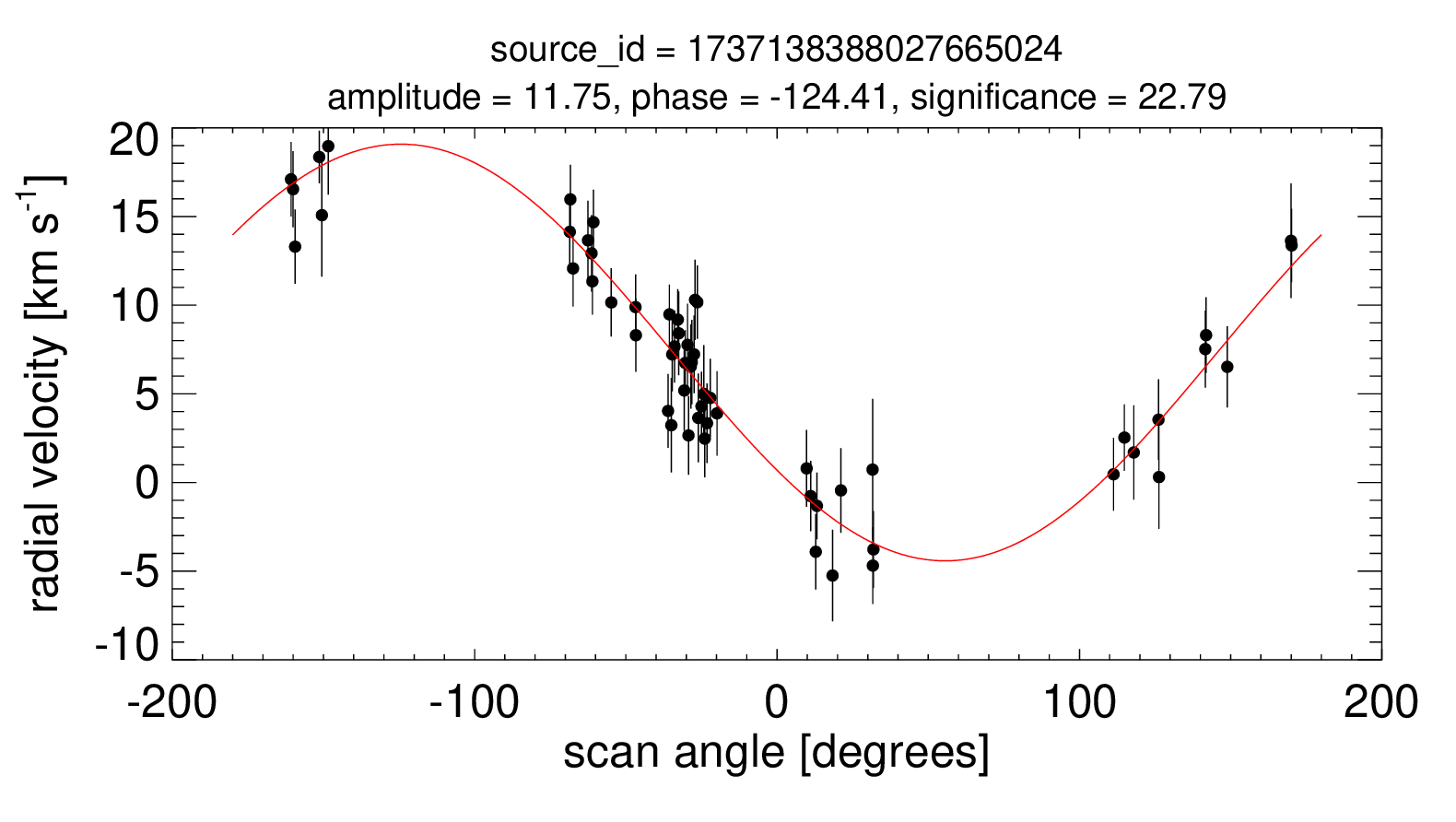}}
	\caption{Fit of the epoch RVs against scan angle, using a sinusoidal function. The 
		\linktoall{all_source_rvs}{scan_angle_signal_significance} listed in the title is high, indicating that the RVs
		are perturbed by undetected binarity.}
	\label{fig scanangle}
\end{figure}

\paragraph{Significant scan angle signal (bit 10).}
Double-lined binaries are recognised by the \texttt{TodCor} module (Sect.~\ref{section double-lined}), and astrometric close binaries are processed 
in the NSS run (Sect.~\ref{section STA processing}). However, resolved or partially resolved binaries may not always be detected.
These may be true gravitationally bound binaries, or accidental line-of-sight pairs (possibly even from the two fields of view seen
simultaneously by the detectors).
The different epoch spectra are usually taken under different scan angles, leading to a perturbation in the measured RVs
for these binaries. To detect this perturbation for all sources that have epoch RVs, the RVs were fitted against the scan angle, using 
a sinusoidal function (Fig.~\ref{fig scanangle}; for details, see the online documentation, \linktoScanAngle{}).
If the coefficients of the fit are too high, the source has a significant scan angle signal
(\linktoall{all_source_rvs}{scan_angle_signal_significance}).
These sources can be recognised by \linktoall{all_source_rvs}{rv_single_method_used} = 5.
While the source radial velocities were not flagged on this basis, all their corresponding epoch radial velocities were set invalid with this bit. 

\paragraph{No radial velocity from pipeline (bit 11).}
This \linktorv{rvs_epoch_parameters_single}{rv_invalid_reason} bit was set when none of the RV modules produced a result. 
It is always set for stars fainter than $G_{\rm RVS}$ magnitude 14, as no epoch RVs are determined for these stars.
For stars brighter than $G_{\rm RVS}$ magnitude 14, the main reason for this bit to be set 
is that the maximum of the cross-correlation function (or the minimum of the $\chi^2$ function) is at the edge of the
RV grid that is explored.
The bit is also set for sources where
the fraction of emission-line epochs (\linktoall{all_source_rvs}{fraction_emission_lines}) is larger or equal to 0.4.

\paragraph{Excessive standard deviation (bit 12).}
If the epoch RVs were uniformly distributed over the range $-1000$ to $+1000$~$\mathrm{km\,s^{-1}}$, then their standard deviation would be:
\begin{equation}
	\sigma=\frac{2000.0}{\sqrt{12}} = 577 \; \mathrm{km\,s^{-1}}.
\end{equation}
If the standard deviation of the epoch RVs (as listed in \linktoall{all_source_rvs}{rv_std_dev}) is larger or equal
to 577~$\mathrm{km\,s^{-1}}$, then we do not have any significant information about the value of the RV. The source radial
velocity was then flagged as invalid, as well as all the epoch RVs.
 
\paragraph{Template mismatch (bit 13).}
A Uniform Manifold Approximation (UMAP) technique was used on the source data to see where spurious high-velocity stars are
found. The input data to this UMAP include astrophysical parameters, magnitude, and
RV information, and various properties measured on the cross-correlation functions. 
Template mismatch outliers were found in the region of the 2-dimensional UMAP projection where the spurious high-velocity stars are mapped to.
For details of this procedure, we refer to \cite{DR4-DPACP-241}.
When the source was flagged as invalid for this reason, also all the corresponding epoch RVs were flagged.
Additionally, we also set this bit for epoch RVs from sources with \linktoall{all_source_rvs}{rv_atm_param_origin} = 888.
These are stars where we unsuccessfully attempted to correct an inconsistency between the DR4 and DR3 template parameters.
For 14 of these stars, single-lined transits belonging to an assumed SB2 were not 
flagged for this bit.

\paragraph{Large discrepancy between two methods (bit 14).}
In principle, the \texttt{Integrator} module 
(Sect.~\ref{section radial velocity determination}) combines the three RVs into a single one. In some cases, however, only two modules provided a result.
If these two results differ by more than 200 $\mathrm{km\,s^{-1}}$, we flagged the RV as invalid. This is only relevant for $G_{\rm RVS}$ brighter than 11,
as for fainter stars only the \texttt{RvFou} result was used.
When three RVs are available, no similar check is applied as we assume that their median provides an acceptably good value.

\paragraph{Duplicated transit (bit 15).}
Structures in the wings of the \textit{Gaia} point spread function can lead to spurious detections which then become additional sources.
During the astrometry processing many of these spurious sources were flagged. However some duplicated transits remain, which we recognise
when a given source has two epochs which are very nearby in time (less than 1~s). We then assumed that the fainter one is a spurious
detection. 
We flagged the RV of the fainter one as invalid, and we kept only the brighter one for further processing.

\paragraph{Only one valid transit remaining after post-processing (bit 16).}
When (almost) all flagging had been applied to the sources and the epochs, we found that those sources that had only one epoch remaining
frequently also showed spurious high RVs. We therefore flagged these epoch RVs.

\paragraph{No atmospheric parameters associated with the star (bit 17).} 
Due to a bug in the pipeline, a few stars had their $T_{\rm eff}$ incorrectly set to 0.0. The epoch RVs of these stars were flagged as invalid.

\paragraph{Other reasons (bit 62).}
This bit is set for the epoch RVs that are part of an assumed SB2, according to \texttt{TodCor} (\linktorv{rvs_epoch_parameters_single}{rv_assumed_sb2}).
As mentioned in the introductory paragraph to this section,
this latter flagging was not applied correctly in all cases.
It is recommended to also consult the source \linktoall{all_source_rvs}{rv_invalid_reason} when considering using these transits.

\begin{figure*}[ht]
	\centering
	\includegraphics[width=17cm]{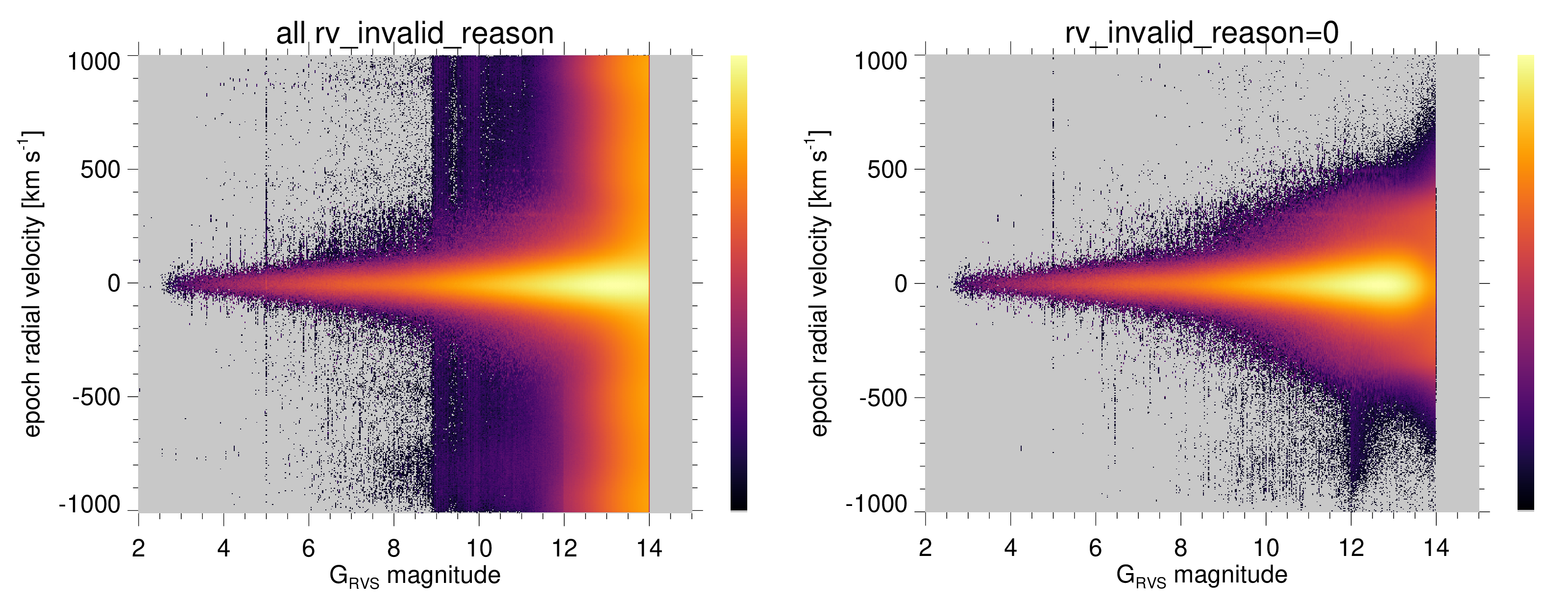}
	\caption{Density plot of the number of epochs as a function of $G_{\rm RVS}$ and epoch RV. The bin size is 0.025 in $G_{\rm RVS}$
		and 4 km\,s$^{-1}$ in RV. The colour
		scale is a logarithmic one.
		The left panel shows all data, without any selection on \linktorv{rvs_epoch_parameters_single}{rv_invalid_reason}, the right panel is with the selection of the valid data
		(\linktorv{rvs_epoch_parameters_single}{rv_invalid_reason} = 0).}
	\label{fig valid vs all}
\end{figure*}

Table~\ref{table numbers} lists the number of transits that are considered as valid (i.e., not flagged by any of the above),
as well as the number of corresponding sources. Just over half of the RVs are marked as valid.
Table~\ref{table invalidreasons} lists the fraction of transits that are set as invalid for the various reasons. 

\begin{table}
		\caption{Fraction of transits (expressed as a percentage) of transit RVs flagged as invalid for the various reasons.}
	\label{table invalidreasons}
\begin{center}
	\begin{tabular}{rlr}
		\hline\hline
		\rule{0pt}{12pt}bit & description & fraction (\%)\\
		\hline
		1 & hot star & $1.665$ \\
		3 & emission line & $0.023$ \\
		6 & large uncertainty & $0.002$  \\
		8 & contamination & $0.363$ \\
		9 & outlier probability & $43.913$ \\
		10 & scan angle signal & $0.011$\\
		11 & no RV & $6.130$ \\
		12 & excessive standard deviation & $0.258$\\
		13 & template mismatch & $1.588$  \\
		14 & method discrepancy & $0.001$  \\
		15 & duplicated transit & $0.016$ \\
		16 & only one transit & $0.191$ \\
		17 & no atmospheric parameters & $2.7 \times 10^{-5}$ \\
		62 & other reasons & $0.010$\\
		\hline
	\end{tabular}
\end{center}
\tablefoot{A transit radial velocity can be invalidated for multiple reasons. Missing bit indices correspond to invalidation reasons that are unused.}
\end{table}

\section{Properties of epoch radial velocities}
\label{section properties epoch RVs}

\subsection{Flagging}

The effect of our flagging of the invalid data can be seen on Fig.~\ref{fig valid vs all}.
The left panel contains both valid and invalid data, and it shows a large number of high-velocity stars, most of which should be considered spurious.
In the right panel, the invalid data have been removed and the number of spurious high-velocity stars is considerably reduced.
Only a `spoke' at very negative velocities for $G_{\rm RVS} \approx 12-12.5$ remains. This is due to Mira-like stars that were incorrectly assigned
the default solar parameters.

There are a number of factors that explain the presence of these spurious high-velocity stars in the invalid data. 
For the fainter ones, noise obviously plays a role:
the RV cannot be well determined, and therefore can become a pseudo-random value. Hence the strong flagging we applied
to eliminate most of these cases (bit 9 of \linktorv{rvs_epoch_parameters_single}{rv_invalid_reason}, Sect.~\ref{section flagging invalid data}).

A second factor is the coincidence of the red-most Calcium line with another strong line for velocity shifts of  
$\pm$~450 and $\pm$~930~$\mathrm{km\,s^{-1}}$. Due to noise, the main peak in the cross-correlation function can be missed,
and this secondary peak could be selected. 
In Fig.~\ref{fig valid vs all} (right panel) we can see a horizontal stripe at 450 $\mathrm{km\,s^{-1}}$ in the $G_{\rm RVS} = 10 - 12$ range, which is due to this effect.
This is discussed in more detail in Appendix~\ref{section a second factor}.

There are also some vertical stripes in Fig.~\ref{fig valid vs all}. Most are due to a few sources that have a large number of transits, where the RVs are highly variable, or more likely, the RVs could not be well determined and were not caught by the flagging. The stripe at $G_{\rm RVS} \approx 5$ is a special case. It is due to a large number of transits with the $G_{\rm RVS}$ value determined by the on-board software (Sect.~\ref{section epoch RVs}). The coding of this quantity does not allow values smaller than $G_{\rm RVS} = 5.016$, and therefore a number of transits accumulate at this value, again with possibly spurious RVs.

\subsection{Numbers}

\begin{figure}
	\resizebox{\hsize}{!}{\includegraphics[]{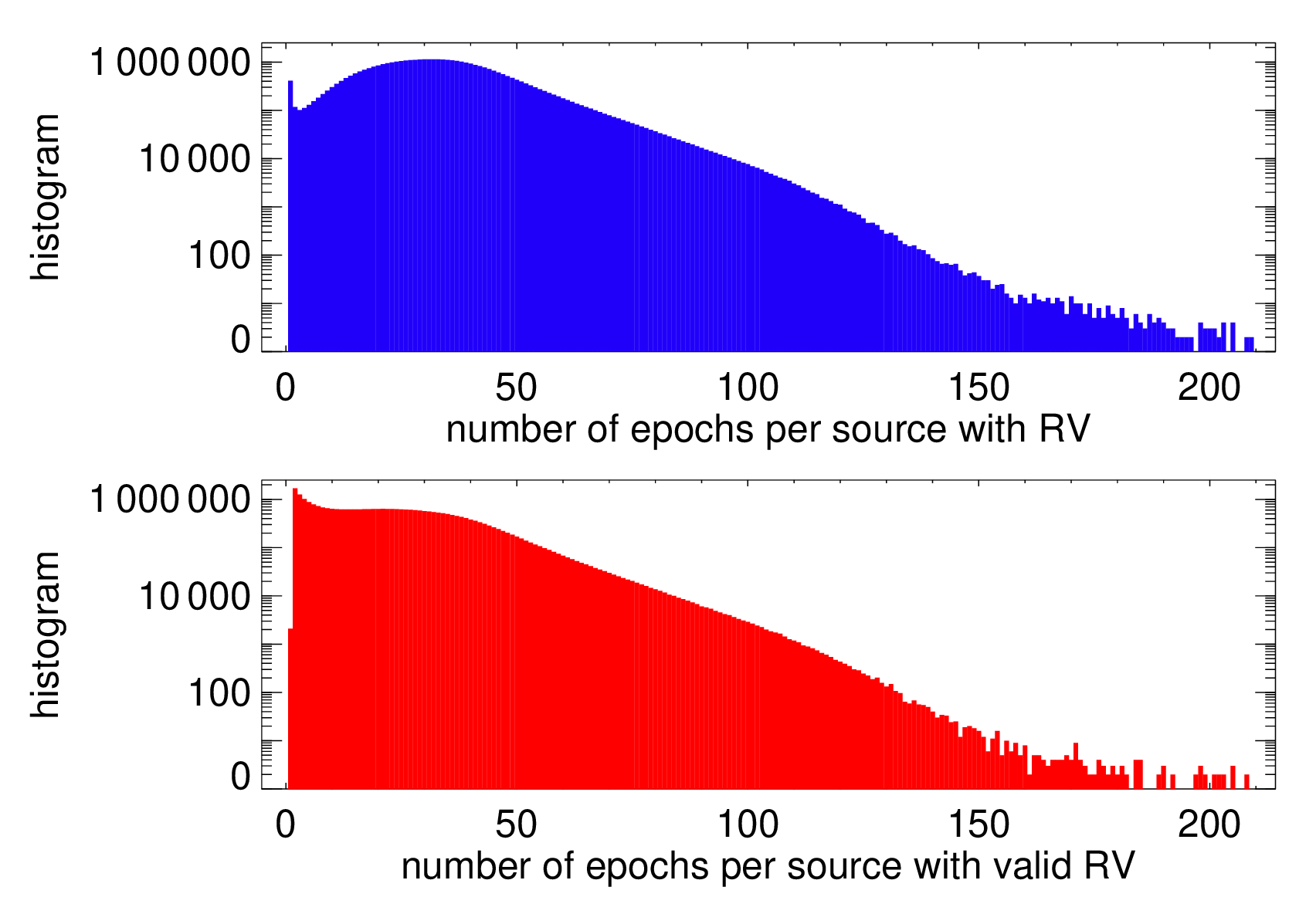}}
	\caption{Histogram of the number of epochs per source with a RV. The top panel shows the result for all RVs,
	the bottom panel for the valid RVs. The bottom histogram cuts off at small numbers, because most sources with only one
    remaining epoch RV have been set invalid (bit 16 in Sect.~\ref{section flagging invalid data}).}
	\label{fig histogram number transits}
\end{figure}

\begin{figure}
	\resizebox{\hsize}{!}{\includegraphics[]{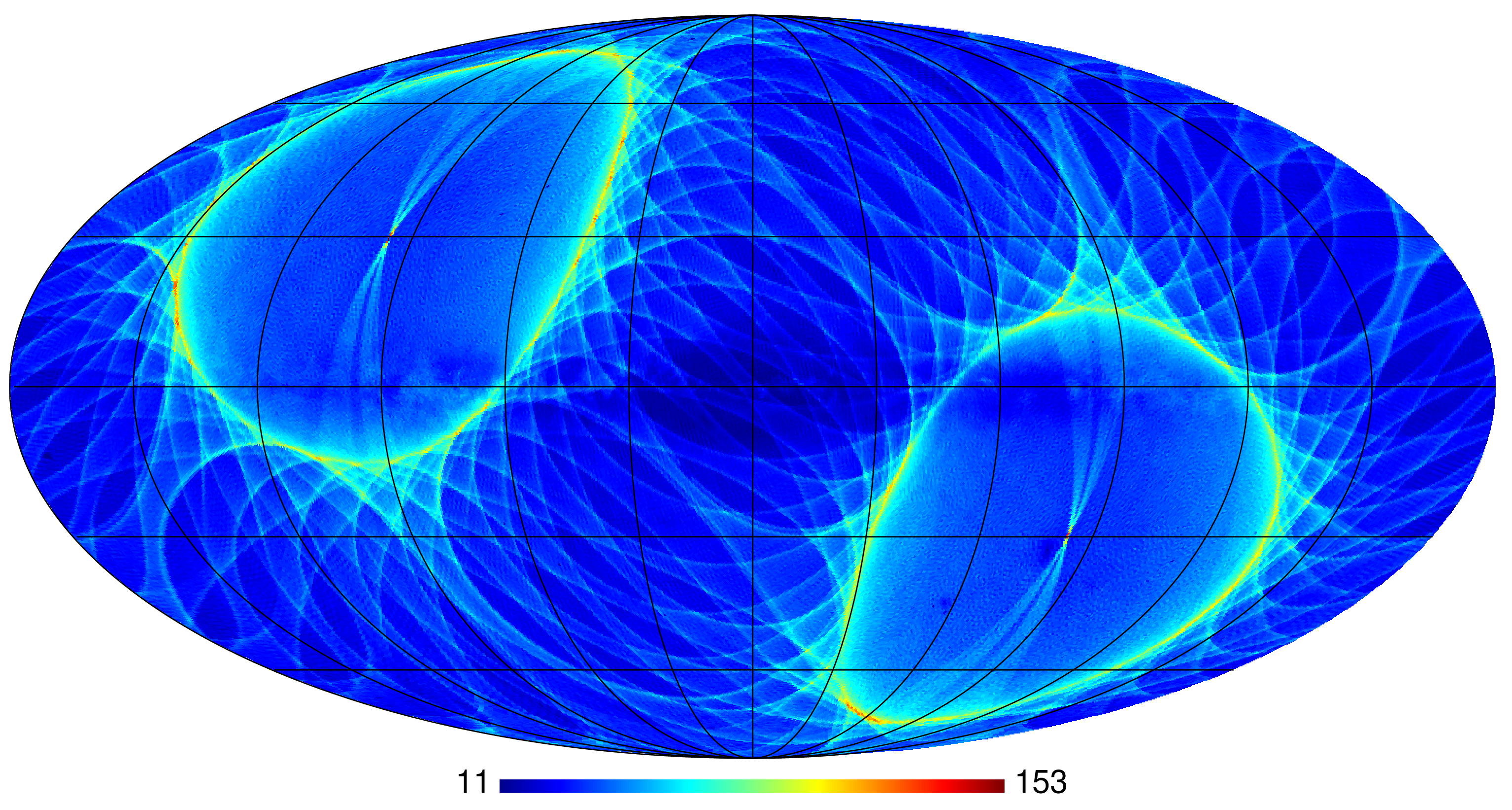}}
	\caption{Sky distribution of the median number of epochs per source with a RV. The figure uses the Mollweide projection in Galactic coordinates, with
		the Galactic centre at the centre of the image and the longitude increasing to the left. Each pixel corresponds to 
		HEALPix level 7. This figure also includes the invalid data.}
	\label{fig sky number transits}
\end{figure}

In Fig.~\ref{fig histogram number transits}, we show the histogram of the number of epochs per source that have a RV. The top panel includes all RVs,
while the bottom one is limited to the valid ones. The number of epochs goes up to 209.
The histogram with all RVs has a broad peak around 34 epochs per source. In the histogram
of the valid RVs, this peak becomes smaller, and the maximum is now at 2 epochs per source.
The distribution over the sky is shown in Fig.~\ref{fig sky number transits}. There we plot the distribution of the median number of epochs
with each pixel (which corresponds to HEALPix\footnote{\url{https://healpix.sourceforge.io}} level 7). The distribution is clearly determined by the \textit{Gaia} scanning law. Especially clear are the
scans around the ecliptic poles, collected at the beginning of the observations when \textit{Gaia} was in ecliptic pole scanning law (EPSL) mode.

\begin{figure}
	\resizebox{\hsize}{!}{\includegraphics[]{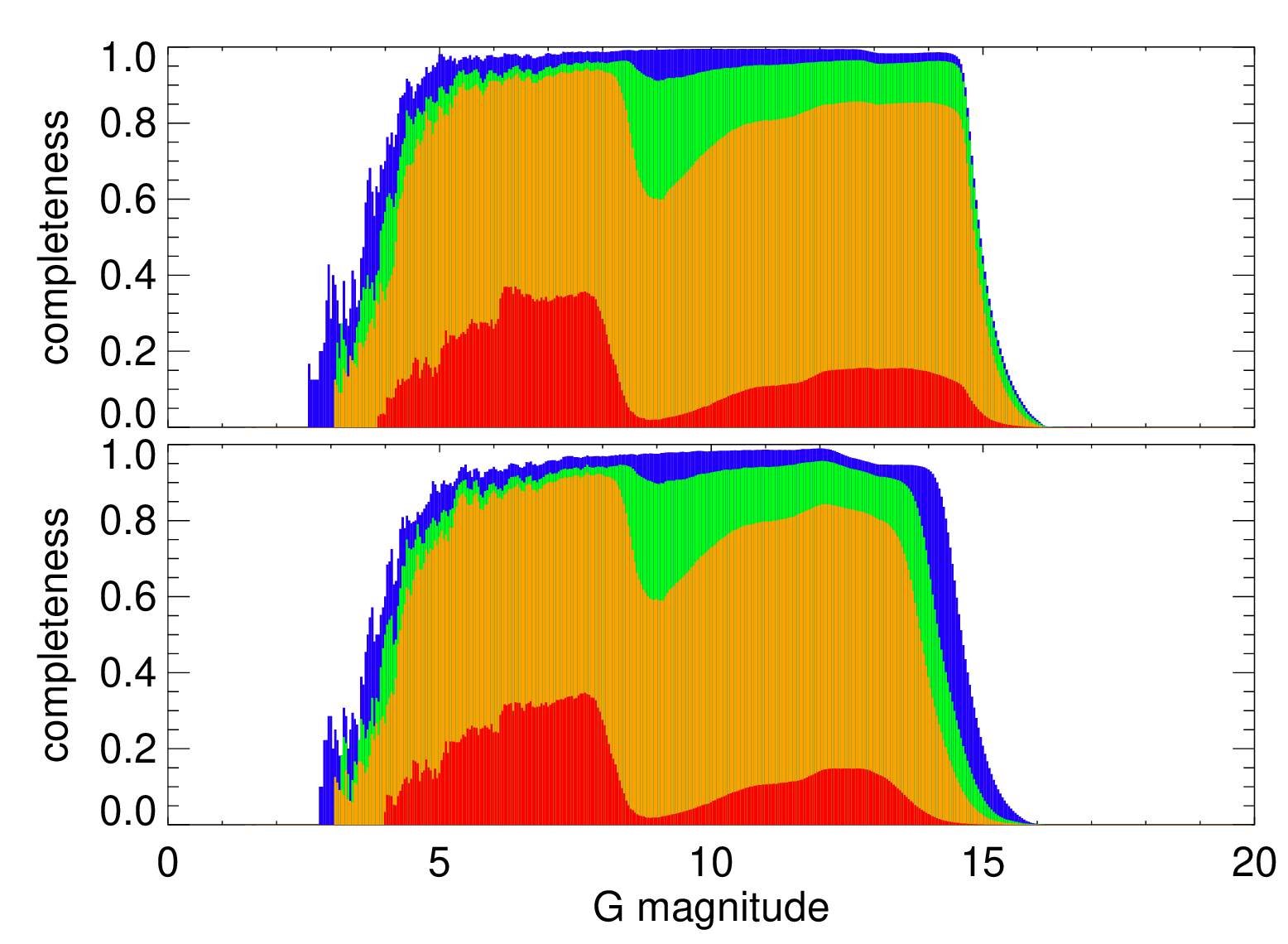}}
	\caption{Completeness of all epoch RVs (top panel) and of the valid RVs (\linktorv{rvs_epoch_parameters_single}{rv_invalid_reason} = 0, bottom panel), compared to all sources in \linktogaiatable{gaia_source}. The bin size is 0.04 in $G$. The colour coding is: 
		blue: one or more epochs, green: 10 or more, orange: 20 or more, red: 50 or more epochs.
		Because the comparison is to the data
		in \linktogaiatable{gaia_source}, the $G$ magnitude is used for the x axis.}
	\label{fig rv completeness}
\end{figure}

The completeness of the epoch RVs is shown in Fig.~\ref{fig rv completeness}.
We measure completeness with respect to the number of \linktogaiatable{gaia_source} sources in a given magnitude bin. 
In this approach we ignore  243\,419 sources with epoch RVs which are not in \linktogaiatable{gaia_source}. 
115\,621 of these sources have at least one valid epoch RV.
We consider the completeness of all epoch RVs (top panel in Fig.~\ref{fig rv completeness}) and that of the valid epoch
RVs (bottom panel). The different colours in the figure show the result for sources with one or more epochs (blue),
10 or more (green), 20 or more (orange), and 50 or more (red). As may be expected, the completeness of all epoch RVs extends to fainter
magnitudes compared to that of the valid RVs.
The decrease in completeness for the higher-number of epochs around G $\sim$ 8.5 magnitude is due to the change from two-dimensional readout windows to 
one-dimensional 
windows \citep[][their Sect.~5.3]{Katz+23}.

\subsection{Validation}

\begin{figure}
	\resizebox{\hsize}{!}{\includegraphics[]{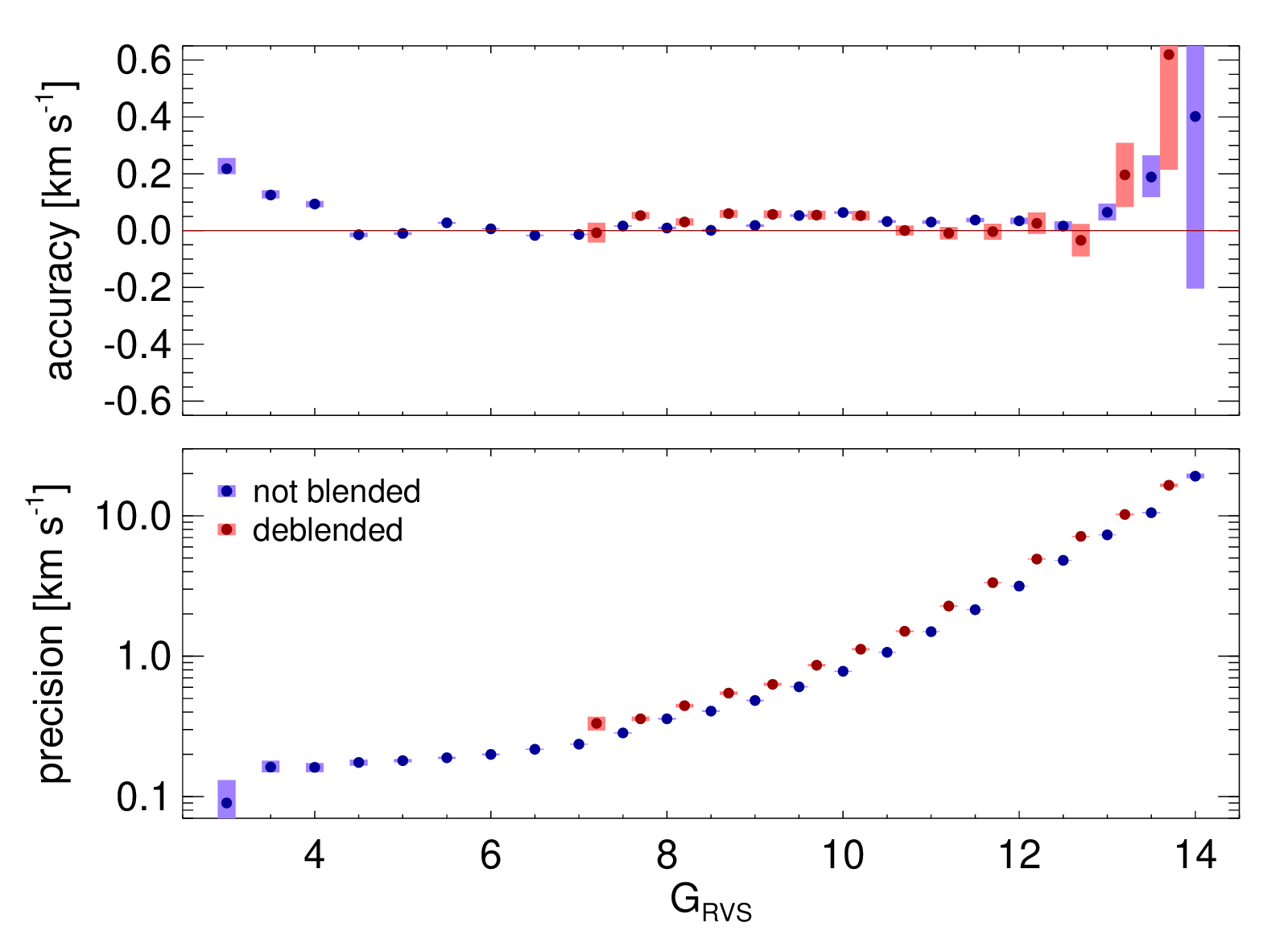}}
	\caption{Comparison between the \textit{Gaia} epoch RVs and the ground-based ones. The top panel shows the accuracy, the bottom panel the precision.
		Each point represents the median of all data in that magnitude bin (the size of the bin is 0.5).
		The shaded areas indicate the 68.3 \% confidence interval (they are sometimes smaller than the symbol used).
We distinguish between transits that had to be deblended and those that are not blended.}
	\label{fig bright rv all}
\end{figure}

As part of the validation of the epoch RVs, we compared them to ground-based values. 
As discussed in Sect.~\ref{section rv and rverror corrections}, when we applied this to the results of a preliminary run, the difference between the \textit{Gaia}
and the ground-based data showed an offset, increasing with magnitude. On the basis of this, a correction was introduced 
during the operational run. The accuracy of the results of the operational run (valid RVs only) is shown in Fig.~\ref{fig bright rv all}.
The ground-based data used are the highest quality ones from \citet{CS18}. To cover the fainter range, we extended these 
with APOGEE DR17 \citep{Apogee} data for stars fainter than magnitude 8.5.
For details of the selection, see \cite{LL:OML-012}.
The top panel shows the accuracy, the median of \textit{Gaia} minus the ground-based RV in each magnitude bin.
The figure shows that the correction is successful: for most of the range, the accuracy is below 50 $\mathrm{m\,s}^{-1}$. The only exceptions are at the very brightest
part, where we do not have enough data, and at the very faintest part, where there is a higher level of noise.

The bottom panel of Fig.~\ref{fig bright rv all} shows the precision (using the internal radial velocity uncertainties,
\linktorv{rvs_epoch_parameters_single}{radial_velocity_error}). The precision is better than 1~$\mathrm{km\,s^{-1}}$ up to $G_{\rm RVS}$ magnitude 10. Beyond that,
the precision quickly becomes worse, reaching $\sim$~20~$\mathrm{km\,s^{-1}}$ at $G_{\rm RVS}$ magnitude 14.
In the two panels, we distinguish between epochs that are not blended and those that had to be deblended.
There is no effect on the accuracy, but the
deblended epoch spectra show a slightly worse precision (by $\sim$~20-30~\%).

\begin{figure}
	\resizebox{\hsize}{!}{\includegraphics[]{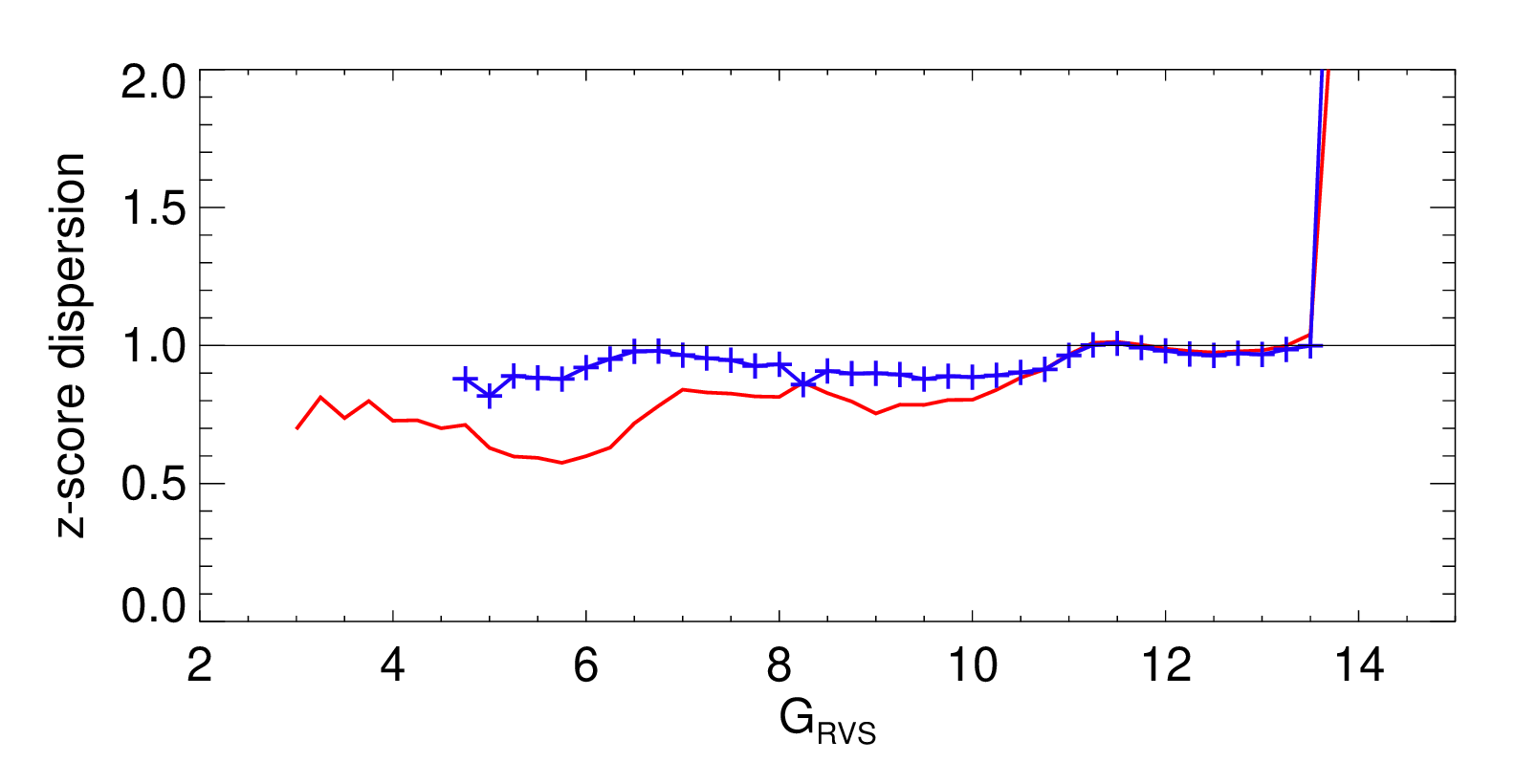}}
	\caption{z-score dispersion test for the \linktorv{rvs_epoch_parameters_single}{radial_velocity_error}. The red line shows the median of the z-score dispersions
		as a function of the $G_{\rm RVS}$ magnitude, and the blue plus signs the median for the highest-quality data.
	The size of the bins is 0.25.}
	\label{fig bright zscore}
\end{figure}

As described in Sect.~\ref{section rv and rverror corrections}, a correction was applied to the uncertainties on the radial 
velocity (\linktorv{rvs_epoch_parameters_single}{radial_velocity_error}), so that their
value agrees better with the dispersion of the RVs. We can now verify this correction, by applying the z-score dispersion test
described in Sect.~\ref{section rv and rverror corrections} to the valid \linktorv{rvs_epoch_parameters_single}{radial_velocity_error} which also have ground-based RVs.
The z-score is determined for each source, by dividing the transit RVs minus their median by their uncertainties. Ideally, we would want the z-score dispersion 
of a source to be 1.0, which
would indicate that the \linktorv{rvs_epoch_parameters_single}{radial_velocity_error} are consistent with the dispersion in the RVs.
Fig.~\ref{fig bright zscore} shows the result of the z-score dispersion test. In this figure, we grouped the z-score dispersions of all sources in bins of $G_{\rm RVS}$ magnitude
and determined the median for each bin. This median is plotted as a function of the $G_{\rm RVS}$ magnitude bin.
The figure
shows the median somewhat below 1.0 for part of the magnitude range, which suggests that the \linktorv{rvs_epoch_parameters_single}{radial_velocity_error} are over-estimated.
The blue plusses are the best-quality ground-based data, and these are much closer to the expected 1.0 value, which shows that the over-estimate
is minor.
An alternative estimate of the radial velocity uncertainty is given by \linktorv{rvs_epoch_parameters_single}{radial_velocity_mc_error}, which is discussed in 
Appendix~\ref{section Monte Carlo}.

\begin{figure}
	\resizebox{\hsize}{!}{\includegraphics[]{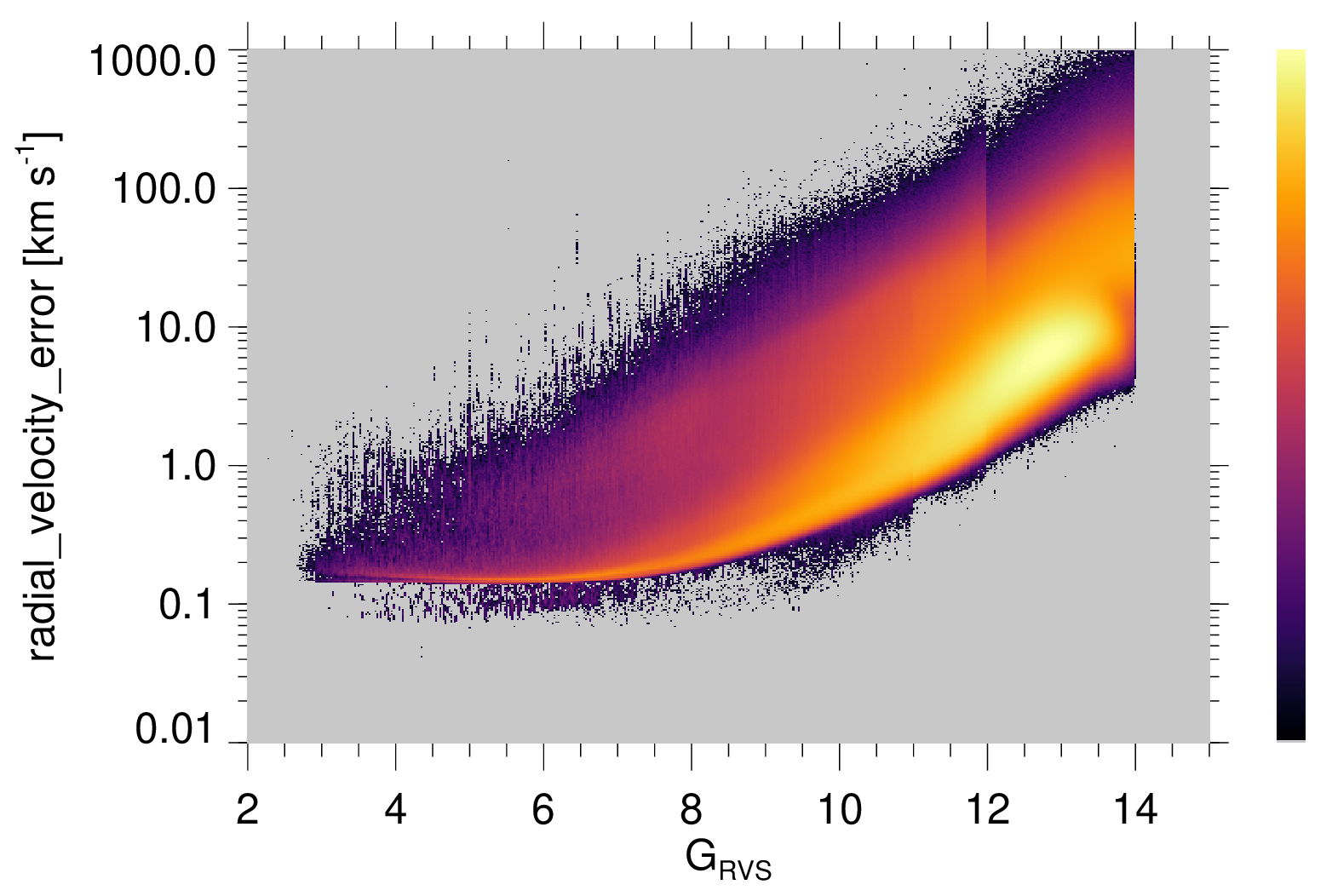}}
	\caption{The distribution of \linktorv{rvs_epoch_parameters_single}{radial_velocity_error}, as a function of $G_{\rm RVS}$.
		The bin size is 0.25 in $G_{\rm RVS}$ and 0.01 in log(\linktorv{rvs_epoch_parameters_single}{radial_velocity_error}).
		The colour scale is logarithmic. The figure includes only valid data.}
	\label{fig radial velocity error}
\end{figure}

Fig.~\ref{fig radial velocity error} gives the two-dimensional density plot of the \linktorv{rvs_epoch_parameters_single}{radial_velocity_error}, as a function of $G_{\rm RVS}$.
As expected, the uncertainty on the RV increases with fainter magnitudes. At any given magnitude, there is a
considerable range of values for the uncertainties. This is due to differences in background and stellar parameters.
The figure shows a jump at $G_{\rm RVS} = 12$. This is related to the flux offset that was applied to spectra fainter than this.
As Fig.~\ref{fig expected S/N} shows, there are a number of spectra just brighter than $G_{\rm RVS}$ magnitude 12 which have a very
low S/N, which then results in a large \linktorv{rvs_epoch_parameters_single}{radial_velocity_error}. For stars fainter than magnitude 12, the flux offset 
was applied and no very low S/N spectra remain, which then results in a smaller \linktorv{rvs_epoch_parameters_single}{radial_velocity_error}.

The presence of molecular bands in the coolest stars complicates the determination of the RVs with our pipeline.
An example is shown in Fig.~\ref{fig examples spectra}. When the spectral lines are nearly wiped out by the strong molecular bands, the resulting epoch 
RVs can show a variability which is not physical. 

Many statistical parameters related to the time-series of the RVs are available in the \linktoalltable{all_source_rvs} table.
They are discussed in detail in \cite{DR4-DPACP-243}.

\section{Use cases}
\label{section some examples}

All epoch spectra that were processed are available in the \textit{Gaia} DR4 archive, as they will be useful to the community. We give just a
few examples of use cases for these spectra.

One use case is the combination of the spectra of a source taking into account possible RV variations. In the 
CU6 pipeline, we explored only a limited number of possibilities to determine the source spectrum: either the RV is constant,
or the LIA technique \citep{DR4-DPACP-236} was used to align the epoch spectra of an astrometric binary before combining them. 
The CU6 pipeline could not make use of the more detailed
analysis of the RVs done by CU4 (looking for binarity) or CU7 (looking for intrinsic variability),
because their processing was done after the CU6 processing was finished. Information from
CU4 or CU7, which is in the \textit{Gaia} DR4 archive, can be used to better align the epoch spectra before combining them into a single source spectrum.

Related to this use case is the possibility of re-combining the spectra after excluding those that show artefacts (Fig~\ref{fig examples artefacts}).
Due to the amount of data that had to be processed by the CU6 pipeline, no detailed filtering of spectra with
artefacts could be done in combining the
spectra. For a more limited dataset such filtering should be possible.

Another use case is the combination of multiple spectra over many sources. 
While the S/N for the fainter stars is very low, the combination of a sufficiently large number of these spectra (over different sources) shows
that there is still substantial spectral information available. Fig.~\ref{fig many spectra} shows a two-dimensional histogram of the fluxes of  13\,692\,078 epoch spectra of 639\,181 randomly selected faint sources.  All spectra have been shifted to their rest-wavelength. 
Besides the Calcium triplet lines, which are clearly visible, there are also many other, fainter lines. 
The combination of these spectra can be limited to a specific range of stellar parameters, parallax, Galactic longitude, and latitude.
Some of the fluxes in Fig.~\ref{fig many spectra} are well below zero, because it is not possible to 
use the flux offset to correct fluxes for both the continuum and the zero-level.

One use case for the RVs is based on the strong flagging we applied. Especially setting bit 9
of \linktorv{rvs_epoch_parameters_single}{rv_invalid_reason} flags a number of good data, as shown in Sect.~\ref{section flagging invalid data}.
A detailed look at these data may recover some of them, allowing to have a usable time-series of RVs.
Similarly, setting bit 1 (hot star) is based on the value for the RV difference we allow between \textit{Gaia} and reference data
(Fig.~\ref{fig hot stars}).
But one could also consider the relative difference, i.e. the difference divided by the intrinsic uncertainty. Using this criterion
may show that the \textit{Gaia} value agrees with the reference value within its intrinsic uncertainty. This could be
useful, e.g., when including hot stars in determining the RV of a cluster.

\section{Conclusions}
\label{section conclusions}

We present that part of the \textit{Gaia} RVS pipeline which delivers the epoch spectra and epoch RVs.
We also applied quality checks to the RVs and flagged those that we judge to be invalid,
providing the reasoning behind this characterisation. In processing
this large amount of data, we did not have the possibility to go into substantial detail in this flagging.
We stress that the data we flagged as invalid are also available in the \textit{Gaia} DR4 archive. This allows 
any user of the data to choose purity or completeness for the specific science question studied. 
With the detailed description we provided, any user can also refine, or overturn, the flagging choices we have made.

We also presented large-scale information about what is available, such as histograms of S/N, median number of spectra per star, and
completeness. For the epoch spectra we draw attention to the substantial number of spectra with low S/N (most spectra
have S/N~$ < 1$). Individual spectra can be damaged by the absence of flux values for certain wavelengths and we point out that some artefacts could remain in some of the spectra.
For the RVs, we provided similar large-scale information, and we discussed the accuracy and precision of the data.

The epoch spectra and RVs made available in \textit{Gaia} DR4 provide an important source of information for 
many astrophysical applications. We urge the astronomical community to explore this rich dataset, always keeping a critical eye on the quality of the data, but also on the flagging choices that we made.

\begin{acknowledgements}
This work presents results from the European Space Agency (ESA) space mission {\it Gaia}. {\it Gaia} data are being processed by the {\it Gaia} Data Processing and Analysis Consortium (DPAC). Funding for the DPAC is provided by national institutions, in particular the institutions participating in the {\it Gaia} Multilateral Agreement (MLA). The {\it Gaia} mission website is \url{https://www.cosmos.esa.int/gaia}. The {\it Gaia} archive website is \url{https://archives.esac.esa.int/gaia}. The detailed list of acknowledgements for the {\it Gaia} mission and data processing can be found in \citet{DR4-DPACP-297} and at \url{https://gea.esac.esa.int/archive/documentation/GDR4/Miscellaneous/sec_acknowl/}. Instructions for how to acknowledge the use of {\it Gaia} data are given at \url{https://www.cosmos.esa.int/web/gaia-users/credits}.
This work has used the following software products:
NumPy \citep[][\url{https://numpy.org}]{harris2020array},
IDL (\url{https://www.nv5geospatialsoftware.com/Products/IDL}), and the
HEALPix package \citep{HEALPix}.
We thank the anonymous referee for the careful reading of the paper and for comments that improved its clarity.
\end{acknowledgements}

\bibliographystyle{aa}
\bibliography{aa62554-26}

\begin{appendix}
\nolinenumbers

\section{Data reduction details: epoch spectra}
\label{section epoch spectra}

The CU6 pipeline processes the RVS data by determining the background flux, calibrating the instrument, and applying the calibrations
to  provide background-subtracted and wavelength-calibrated CCD spectra.
The pipeline also deblends the CCD spectra of sources that have overlapping RVS windows.
Epoch spectra with strong emission lines are recognised by the pipeline \citep{DR4-DPACP-239}.
The wings of the RVS bandpass filter are removed by cutting away data beyond the 846.0 -- 870.5~nm range.
The spectra are then shifted in RV to the solar system barycentric reference 
frame.
The best-fitting template for the transit spectrum is determined; for most stars this is based on the stellar parameters that are provided as auxiliary input
to the pipeline. When this information is missing, the best-fitting template out of a restricted set of 28 templates is used for bright stars, or solar
values for stars fainter than $G_{\rm RVS}$ magnitude 12.

In the CU6 pipeline, the spectra are also shifted in RV to correct for a small 
systematic offset of the RV with magnitude
(see Appendix~\ref{section rv and rverror corrections}).
This shift is applied to the grid of wavelengths on which the spectrum is defined. 
No interpolation or resampling of the fluxes is needed in this operation.
The RV correction is listed in \linktorv{rvs_epoch_parameters_single}{rv_systematic_corr}.

\subsection{Epoch processing}
\label{section STA processing}

The operational run of STA-MTA was split into three parts. The brightest stars ($G_{\rm RVS} \le 14$) were processed in the bright run, the fainter
ones ($G_{\rm RVS} > 14$) in the faint run. Additionally, there was an NSS run, for candidate astrometric binaries with $G_{\rm RVS} \le 14$.
The $G_{\rm RVS}$ magnitude used to decide between the bright and NSS runs on the one hand 
and faint run on the other hand is the one listed in the
\linktoall{all_source_rvs}{external_apparent_grvs} column.

The main distinction between the bright and faint run is that, in the faint run, no epoch RVs are determined,
as the S/N of the spectra is too low to obtain a useful result. In both runs, the epoch spectra are determined, and
STA provides the cross-correlation functions which are then further processed by MTA.
The NSS run is the same as the bright run, except that 
a small correction is applied to the wavelength scale of the spectra to account for the
offset in astrometric position of the brighter component compared to the reference astrometric position (because that reference position 
is averaged over the two binary components).
The number of epochs and sources that were processed in each of the three runs is listed in Table~\ref{table numbers}.

\subsection{Excluded CCD spectra}
\label{section excluded CCD spectra}

For calibration purposes, the spectra of some faint stars (i.e. calibration-faint stars) are transmitted to the ground station,
but we excluded these from the processing.
We also excluded negative spectra from stars that are brighter than $G_{\rm RVS}$ magnitude 12.
A negative spectrum is detected during the processing preceding STA, when the total flux is negative over the inner two-thirds of the
wavelength range.
CCD spectra that have too many saturated fluxes, or too many cosmic rays, were also excluded from further processing.
Emission-line spectra were not excluded from the combination of the spectra, but they do not provide a RV
(Appendix~\ref{section radial velocity determination}).
When the spectrum shows significant spikes and structures that are not emission lines
(bit 62 in \linktorv{rvs_transit_description}{ccd_invalid_reason}),
it was excluded from further processing.
The normalisation procedure (Appendix~\ref{section normalisation}) further excluded spectra with large cosmic rays.

When two stars are close to each other on the sky, the two-dimensional RVS windows assigned to them may partially overlap, blending
the two spectra. In that case, the part of the pipeline that runs before STA-MTA
deblends the two spectra \citep{DR3-Seabroke, DR3-DPACP-154}. In principle, these deblended spectra were not 
excluded, but those fluxes that are badly deblended were flagged. When too many of these were flagged, the CCD spectrum was excluded from further
processing. To be able to ignore the bad fluxes in the subsequent processing, a mask was created. This mask takes into account
badly deblended fluxes, saturated fluxes, and cosmic rays. 

The \linktorv{rvs_transit_description}{ccd_invalid_reason} contains the reason for which a CCD spectrum was excluded.

\subsection{Normalisation of the CCD spectra}
\label{section normalisation}

The normalisation of a sufficiently bright CCD spectrum (i.e., with an epoch $G_{\rm RVS}\le 12$, and a median of the flux $> 30$) and a 
template
$T_\mathrm{eff}$ (\linktoall{all_source_rvs}{rv_template_teff}) between 3500 and 6500 K, is based on determining a second-degree polynomial that represents the pseudo-continuum. 
An iterative procedure was used, where in each iteration, fluxes that are 3 sigma lower or 10 sigma higher than the estimated continuum, were removed and
the estimated continuum was redetermined by fitting the remaining fluxes. 
For the sigma used here, we assumed Poisson statistics, so it is given by the square root of the flux.
For emission-line spectra,
the 3 sigma and 10 sigma criteria were flipped. The iteration stops when no more fluxes are 
removed.
The spectrum was then normalised by dividing the fluxes and the corresponding flux errors by the final second-degree polynomial.

\begin{figure}[ht]
	\section{Example spectra}
	\label{section example spectra}
		\begin{minipage}[b]{1.00\textwidth}
			\centering
	\includegraphics[width=17cm]{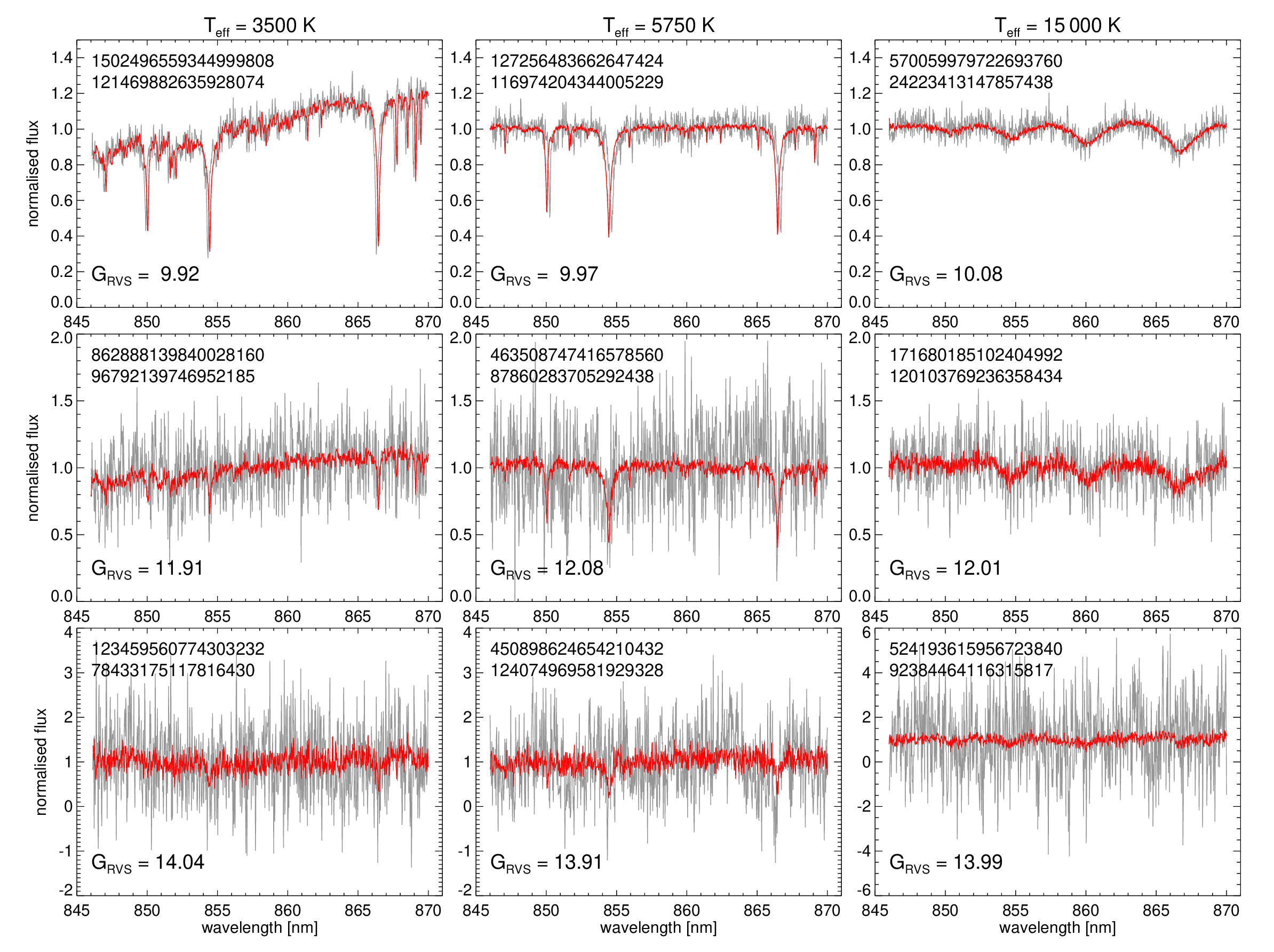}
\caption{Examples of epoch spectra. The left column shows spectra for template $T_{\rm eff}$ = 3500 K, the middle column for 5750 K, and the 
	right column for 15\,000 K. The top row has spectra for $G_{\rm RVS} \approx 10$ (the exact $G_{\rm RVS}$ value is listed
	in the bottom left corner of each panel),
	the middle row for $G_{\rm RVS} \approx 12$, and the bottom row for $G_{\rm RVS} \approx 14$. The black line shows the epoch
	spectrum, the red line the source spectrum combined over all its transits. The \linktorv{rvs_epoch_parameters_single}{source_id} and \linktorv{rvs_epoch_parameters_single}{transit_id} are listed in the top left
	corner of each panel. 
	The top panel for $T_{\rm eff}$ = 3500 K shows the effect of the degraded normalisation 
	(fluxes divided by the median instead of by a second-degree polynomial). It was applied to spectra with
	these low temperatures, as they show a significant gradient in their flux due to the presence of molecular bands
	(Appendix~\ref{section normalisation}).
	The top panel for $T_{\rm eff}$ = 5750 K shows a clear RV offset between the transit and source spectrum. This is because the transit
	spectrum is in the barycentric frame while the source spectrum is in the rest frame of the star.}
\label{fig examples spectra}
	\end{minipage}%
\vspace{20pt}
	\begin{minipage}[t]{0.49\textwidth}
		\setlength{\parindent}{15pt}
		\noindent
		In Fig.~\ref{fig examples spectra}, we give some examples of single-lined spectra. Three values of $T_{\rm eff}$ and three values of
		$G_{\rm RVS}$ were chosen to illustrate how the spectra depend on stellar parameters and S/N. We also overplot the combined
		source spectrum on each of the figures to show the improvement in S/N when the epoch spectra are combined into a single source spectrum.
		
				An example of some transit spectra from an SB2 is shown in Fig.~\ref{fig examples double lined}. It shows a clear splitting of the
		spectral lines in some of the transits. For SB2 spectra, no combined source spectrum is produced by the pipeline.
		
		Because of the amount of data that had to be processed,
		it is unavoidable that some artefacts remain. In Fig.~\ref{fig examples artefacts}, we show some examples of such artefacts.
	\end{minipage}%
	\hfill
	\begin{minipage}[t]{0.49\textwidth}
		\vspace{-20pt}%
\includegraphics[width=\linewidth]{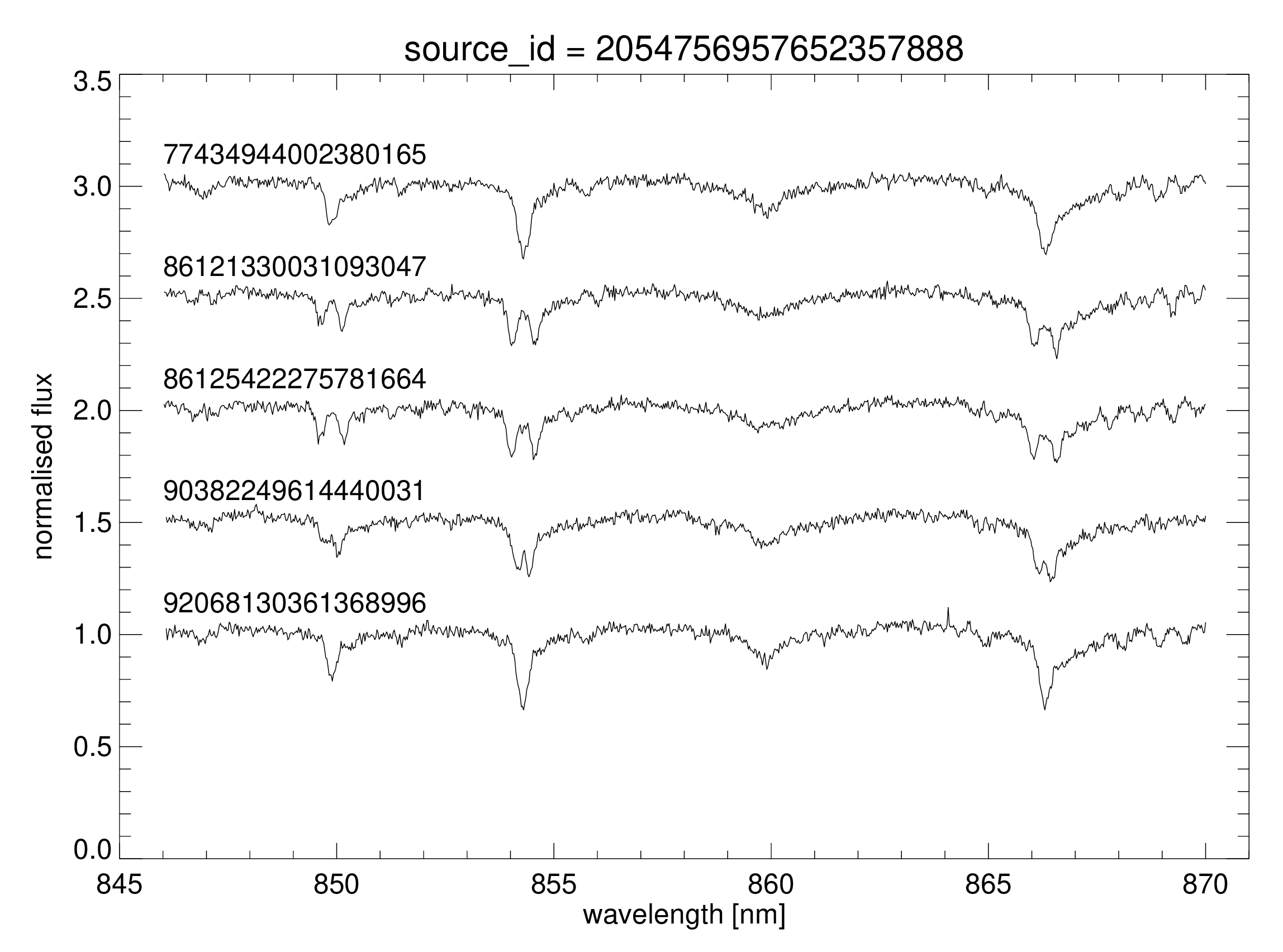}
\caption{Example of some epoch spectra of an SB2. The selection shows both double-lined and single-lined spectra.
	The \linktorv{rvs_epoch_parameters_double}{source_id} is listed at the top, the \linktorv{rvs_epoch_parameters_double}{transit_id} next to each spectrum. The spectra have been offset in flux to avoid
	them overlapping.}
\label{fig examples double lined}
	\end{minipage}
\end{figure}

For bright spectra (epoch $G_{\rm RVS} \le 12$) that have a 
lower median flux ($\le 30$) and 
a template $T_\mathrm{eff}$ 
(\linktoall{all_source_rvs}{rv_template_teff})
between 3500 and 6500 K, we no longer have a sufficiently high
S/N to determine a valid polynomial pseudo-continuum. We therefore applied a so-called degraded normalisation,
where the pseudo-continuum is simply a constant, taken to be equal to the median of the fluxes. 
The fluxes and corresponding flux errors were then divided by this constant.
The same degraded normalisation was used for bright spectra with $T_\mathrm{eff} \le 3500$~K, as at these temperatures
strong molecular bands can appear in the RVS spectrum, which makes the determination of the pseudo-continuum difficult.
This can lead to a strong flux gradient remaining in the spectrum, as seen in the 3500~K spectrum
in Fig.~\ref{fig examples spectra} (top left panel).
The degraded normalisation was also used when the polynomial normalisation described in the previous paragraph fails.
The use of the degraded normalisation is noted by the 
bit \texttt{isDegradedNormalisation} in \linktorv{rvs_transit_description}{ccd_status}.

Epoch spectra with a magnitude $G_{\rm RVS}$ $\le 12$, a median of the flux $> 30$, and a 
template $T_\mathrm{eff} \ge 6500$~K were normalised 
differently. 
For these hot stars, \cite{Blomme+23_DR3} show that the normalisation
of the template and that of the observed spectrum can be quite different, leading to an offset in the resulting RV.
We therefore used a normalisation technique \citep[based on][]{Santos-Peral+20} where the normalised 
template
serves as a reference to normalise the observed spectrum.
The ratio between the normalised template and the observed spectrum is fit with a second-degree polynomial.
Iteratively, points that are too far away from the polynomial are removed and the fit is made again.
This iteration is applied a number of times, with increasingly sharper clipping.
The final fit is then interpolated and used to multiply with the observed spectrum, resulting in the normalised 
observed spectrum.

Fainter spectra (epoch $G_{\rm RVS} > 12$) frequently have significantly negative
fluxes. We attribute this to the correction of the straylight background \citep{DR4-DPACP-241} 
which is not
accurate
enough for sources with a low flux on a relatively
high background. For these spectra, we therefore introduced a flux offset. 
This is a single value which is added to all the fluxes to bring
the median of the fluxes up to (or down to) the expected
flux level. 
This expected flux level, in turn, is found from the $G_{\rm RVS}$ magnitude that can be estimated from the \textit{Gaia} RP low-resolution spectroscopic 
data\footnote{There are some exceptions to this, detailed in the data model documentation of \linktoall{all_source_rvs}{external_apparent_grvs}.}
using the conversions described in \cite{Sartoretti+23}. 
We then applied the degraded normalisation to these spectra.
The bit \texttt{isfluxOffsetApplied} in \linktorv{rvs_transit_description}{ccd_status} indicates if a flux offset was applied.

\subsection{Combining the CCD spectra}
\label{section combining CCD spectra}

The normalised CCD spectra were then combined into a single epoch spectrum. To do so, they were first resampled to a wavelength grid with a constant step
($\Delta \lambda = 0.025$~nm) covering the wavelength range of 846 -- 870 nm. 
The resampling was applied to both the flux and the flux
errors. For each wavelength, we took the average of the three fluxes and the root-mean-squared average of the flux errors. 

Although the three spectra were normalised, the resulting epoch spectrum needed to be normalised again. For this, we used 
the pseudo-continuum that is constant at the level of the median.
The resulting fluxes and flux errors are available in the archive
as \linktorv{rvs_epoch_spectrum}{flux}[i] and \linktorv{rvs_epoch_spectrum}{flux_error}[i].
Double-lined spectra, and spectra where the median is negative were not normalised. These spectra can be recognised by the value
of \linktorv{rvs_epoch_spectrum}{normalisation_method}, as documented in the data model description.

\section{Data reduction details: epoch radial velocities}
\label{section epoch radial velocities}

The way the epoch RVs are determined by the STA pipeline is described in some
detail in \cite{Sartoretti+18} for DR2 and \cite{Blomme+23_DR3} for DR3. 
Here we provide only a short summary, and point out any differences with respect to the previous data releases.
More details are given in \linktoSTA{} of the online archive documentation.

The RV is determined in STA by comparing the observed spectrum to a template spectrum that is shifted in RV.
Three distinct methods use this technique, and the final value of the RV is the median of the three.
Additionally, the \texttt{TodCor} module \citep{DR4-DPACP-269} searches for double-lined spectra.
This is discussed in Appendix~\ref{section double-lined}.

We explore the RV range $-1000~\mathrm{km\,s^{-1}}$ to $+1000~\mathrm{km\,s^{-1}}$. This range is large enough to cover
the combination of the largest possible galactic rotation velocity and a superposed largest binary orbital velocity.

\subsection{Synthetic spectrum choice}
\label{section template choice}

The template that is required in the STA pipeline is based on a synthetic spectrum that is convolved with
the line-spread function (LSF) and, possibly, with a rotational broadening.
The choice of the synthetic spectrum is determined in the part of the pipeline that runs before STA
\citep{DR4-DPACP-241}.

For the brightest, hottest stars, a special processing (\texttt{ReDetermineApHotStars})  was used to determine the most appropriate synthetic spectrum.
This code was already used for DR3 \citep{Blomme+23_DR3} and was updated for DR4 to improve its computation speed \citep{LL:RHB-013}.
Sources where \texttt{ReDetermineApHotStars} was used can be identified 
by the \linktoall{all_source_rvs}{redetermine_ap_hot_stars} flag.
As shown in \cite{Blomme+23_DR3}, the template parameters found by \texttt{ReDetermineApHotStars} can be very different from the
astrophysical parameters.

The astrophysical parameters that serve as input to CU6 are listed in
\linktoall{all_source_rvs}{rv_atm_param_star_teff},
\linktoall{all_source_rvs}{rv_atm_param_star_logg}, and 
\linktoall{all_source_rvs}{rv_atm_param_star_fe_h}.
The template parameters on the other hand are listed in 
\linktoall{all_source_rvs}{rv_template_teff},
\linktoall{all_source_rvs}{rv_template_logg}, and 
\linktoall{all_source_rvs}{rv_template_fe_h}. 
These astrophysical and template parameters should not be confused with differently named stellar parameters listed in 
\linktogaiatable{gaia_source} or in the detailed astrophysical parameter tables.

The \texttt{GenerateTemplate} module then convolves the chosen synthetic spectrum
with the LSF appropriate for that CCD, field of view, and time interval
(online documentation, \linktoLSF{}). The module can also convolve the spectrum
with a rotational broadening profile.
The wavelength range of the template is larger than that of the observed spectrum,
to allow it to be shifted by $\pm 1000\ \mathrm{km\,s^{-1}}$ in RV. It also has a 10 times higher sampling than the resolution
of the RVS instrument, to allow for accurate interpolation or resampling when shifting in RV.

For the faint run, the observed spectra were first combined into a single epoch spectrum. 
This increases the S/N and it also reduces the processing time, as only one spectrum needs to be processed. 
For these spectra, a specific version of the \texttt{GenerateTemplate} module was used that applies the combined
LSF for the three CCDs to calculate the template. 
The template was then normalised using a code very similar to the one used for the normalisation of the observed
spectra (Appendix~\ref{section normalisation}).

While the stellar parameter range covered by our theoretical spectra is quite large, we do not cover all possible stars.
For example, we do not have synthetic spectra for white dwarfs, which can lead to incorrect RVs
\citep[for an example, see][]{Landstreet+23}.

\subsection{Radial velocity determination}
\label{section radial velocity determination}

Two of the three methods to determine the RV are based on cross-correlation functions: \texttt{RvDir} (in direct space) and \texttt{RvFou} (in Fourier space).
The third method (\texttt{RvMdM}) uses $\chi^2$ minimisation.
The way these methods are called in the STA 
chain
is detailed in the online documentation, and we therefore give only a short summary. A distinction needs to be made between the bright and NSS runs, on the one hand, and the faint run
on the other hand. 

For the bright and NSS runs, a first pass is made by the \texttt{RvFou} module for stars brighter than
$G_{\rm RVS}$ magnitude 12.
The template is generated and normalised
and the three CCD spectra are normalised.
The purpose of this first pass is two-fold: (1) to determine the epoch 
\linktorv{rvs_epoch_parameters_single}{vbroad}\footnote{The quantity \linktorv{rvs_epoch_parameters_single}{vbroad} is measured using a rotational broadening kernel; its value therefore
	includes $v \sin i$, but it can also be influenced by any other source of line broadening (macroturbulence, residual instrumental effects, etc.).} 
velocity and its corresponding uncertainty, and (2)
to run \texttt{TodCor} to see if the spectra are double-lined or if the source is an SB2-type spectroscopic binary. \texttt{GenerateTemplate} in this
first phase generates a template that is not rotationally broadened, which allows the \texttt{RvFou} module to determine the epoch
\linktorv{rvs_epoch_parameters_single}{vbroad}
\citep{DR4-DPACP-242}. 

\texttt{TodCor} starts by comparing the goodness-of-fit of a single-lined model against that of 
a double-lined model where both components have the same template parameters. If a double-lined model is more
likely, \texttt{TodCor} then proceeds by exploring the combinations of a limited set of 28 templates
\citep[see Table 2 of][]{Sartoretti+18}, and makes a final decision if the epoch spectrum is 
double-lined.
To decide whether the source is a potential SB2 binary, TodCor requires that at least ten epoch spectra are double-lined because the conclusion that any one spectrum 
	is double-lined could
be incorrect due to noise. We note that further processing in CU4 is required to determine if this potential SB2 is a true SB2 or a chance alignment of two stars. In addition, TodCor also needs to take into account that for some orbital phases of an SB2 the radial velocity difference
can be so small that only a single-lined epoch spectrum is seen.
Double-lined epoch spectra are then ignored in the further STA
processing, as well as any single-lined epoch spectra that are part of a source found to be a potential SB2 by \texttt{TodCor}.

The bright and NSS runs then continue with a second phase for all stars of these runs (i.e. brighter than $G_{\rm RVS}$  magnitude 14).
It starts with the choice of the vbroad value to be used by \texttt{GenerateTemplate}. We do not use the 
epoch \linktorv{rvs_epoch_parameters_single}{vbroad} for this,
as at this stage of the processing it has not yet been validated.
Instead, for most stars, the value
was taken from a piece-wise linear 
function as a function of $\log (\linktoall{all_source_rvs}{rv_template_teff}$). 
For stars that passed through \texttt{ReDetermineApHotStars}, the vbroad determined by that module was used.
The template is generated and normalised, as well as the three CCD spectra.
The three RV 
modules\footnote{Preliminary runs of the code   
	showed that \texttt{RvDir} and \texttt{RvMdM} results have a repeating pattern in their radial
	velocities for fainter stars. For this reason, only \texttt{RvFou} was applied for stars fainter than $G_{\rm RVS}$ magnitude 11.} 
were then run.
The \texttt{Integrator} combines the RVs from the three modules
and determines the final value by taking the 
median. Depending on which modules delivered a valid result, the final value is that of one of the modules, or the mean of two of them.
For sources brighter than $G_{\rm RVS}$ magnitude 11, 48\% of the final values are due to \texttt{RvDir}, 26\% to \texttt{RvMdM},
23\% to \texttt{RvFou}, 3\% due to the mean of \texttt{RvFou}, and \texttt{RvMdM} and a much smaller fraction due to the other possible
combinations of two RV modules. Sources fainter than $G_{\rm RVS}$ magnitude 11 have their value only from \texttt{RvFou}.
The \texttt{Integrator} also determines the combined value of the RV uncertainty. To this uncertainty a correction was 
applied (Appendix~\ref{section rv and rverror corrections}).
The column \linktorv{rvs_epoch_parameters_single}{radial_velocity_status} contains the information about which RV module results were used by the \texttt{Integrator}. This
column is described in detail in the data model documentation.

The faint run was applied to those stars with $G_{\rm RVS} > 14$.
For these sources, we combined the three CCDs into a single spectrum (as in Appendix~\ref{section combining CCD spectra}). This
increases the S/N of the spectrum we process, and also reduces the required computing time.
Only the `second phase' was run for these sources: the piece-wise linear function was used to determine the vbroad with which the
template is 
broadened. 
No epoch RVs were determined, as these would not be useful for such low S/N data.
Only the Fourier cross-correlation functions were determined for each epoch. These were then used by MTA to
derive the source RV.

Although we do not have the appropriate templates for spectra with emission lines, we did
try to determine their RVs. Because this attempt was not successful, no RVs for emission-line
epoch spectra are available in the archive.

\subsection{Corrections to radial velocity and radial velocity uncertainty}
\label{section rv and rverror corrections}

By comparing the results of a preliminary run to ground-based RVs, we found that there is an offset in RV which increases with magnitude. 
The reason for this offset is the charge transfer inefficiency (CTI) effect, as explained in \citet[][Sect.~6.1]{Katz+23}.
The offset can be approximated by a polynomial, and we used this polynomial to correct the measured RVs.
This is similar to the procedure in DR3, but contrary to DR3, we did not apply the correction to the measured RVs. Instead
we applied it to 
the CCD spectra (by shifting the wavelengths) when they enter the STA pipeline.
Details of this correction are given in the DR4 online documentation (\linktoSTA{}).
The value used for the correction is listed in \linktorv{rvs_epoch_parameters_single}{rv_systematic_corr} 
in the table \linktorvtable{rvs_epoch_parameters_single}
for the single-lined transits 
and in \linktorv{rvs_epoch_parameters_double}{rv_systematic_corr} 
in the table \linktorvtable{rvs_epoch_parameters_double}
for the double-lined ones.

The preliminary run also showed that the RV uncertainties are underestimated when compared to the dispersion of the epoch RVs. 
These were corrected in a similar way as in DR3. The corrected uncertainty ($\mathrm{RV}_\mathrm{uncert,corr}$) is derived
from the uncorrected one ($\mathrm{RV}_\mathrm{uncert}$) by
$\mathrm{RV}_\mathrm{uncert,corr} = \sqrt{A + B (G_\mathrm{RVS}) \times \mathrm{RV}_\mathrm{uncert}}$,
where $A$ is a constant and $B$ a polynomial depending on the  $G_\mathrm{RVS}$ magnitude.
To determine  
$A$ and $B$, we consider, for every source, the quantity 
$\mathrm{z\text{-}score} = (\mathrm{RV}_\mathrm{i}-\mathrm{median}(\mathrm{RV}_\mathrm{i}))/\mathrm{RV}_\mathrm{uncert,i}$,
where $\mathrm{RV}_\mathrm{i}$ and $\mathrm{RV}_\mathrm{uncert,i}$ are the RV and the corresponding uncertainty
at epoch $i$ of a given source.
If the $\mathrm{RV}_\mathrm{uncert,i}$ are a correct description of the uncertainty on $\mathrm{RV}_\mathrm{i}$, the dispersion on the z-scores should be 1.0. By adjusting $A$ and $B$ we can achieve this in a statistical sense for the sources in the preliminary run.
Further details are given in the online documentation, \linktoErrorCorr{}.
The 
column \linktorv{rvs_epoch_parameters_single}{radial_velocity_error} contains the corrected RV uncertainty, while the uncorrected version is in \linktorv{rvs_epoch_parameters_single}{raw_radial_velocity_error}.
The uncertainty correction was not applied to data in the \linktorvtable{rvs_epoch_parameters_double} table.

\subsection{Double-lined spectra and SB2 binaries}
\label{section double-lined}

The previous sections describe how most of the RVS spectra were processed. In this section, we detail different processing steps that were applied to some of the data.

For bright stars ($G_{\rm RVS}< 11$), 
\texttt{TodCor} \citep{DR4-DPACP-269}
explores the possibility that an epoch spectrum is double-lined, or that the source is an
SB2 spectroscopic binary. It does so by comparing the goodness-of-fit of a single template to the observation versus the goodness-of-fit of a combination of two
templates with differing RVs. If \texttt{TodCor} decides the epoch spectrum is double-lined, the resulting RVs are
stored in the table \linktorvtable{rvs_epoch_parameters_double}. This table contains 787\,312 epochs.
The RVs stored there are the ones determined by \texttt{TodCor}; the RVs
determined by the other RV modules are not stored. Epoch spectra of the same source that were not judged to be double-lined
have their information stored in \linktorvtable{rvs_epoch_parameters_single}. 
When the source was found to be an SB2, \texttt{TodCor} also
set \linktoall{all_source_rvs}{rv_assumed_sb2} (this column is also present in the tables \linktogaiatable{gaia_source},
\linktorvtable{rvs_epoch_parameters_single}, and \linktorvtable{rvs_epoch_parameters_double}). 
The fraction of epochs that are double-lined is listed in \linktogaia{gaia_source}{fraction_double_lined}.
Further details about \texttt{TodCor} can be found in \citet{DR4-DPACP-269}.

\onecolumn

\clearpage

\begin{figure}[t]
	\centering
	\begin{minipage}[b]{0.49\textwidth}
		\includegraphics[width=\linewidth]{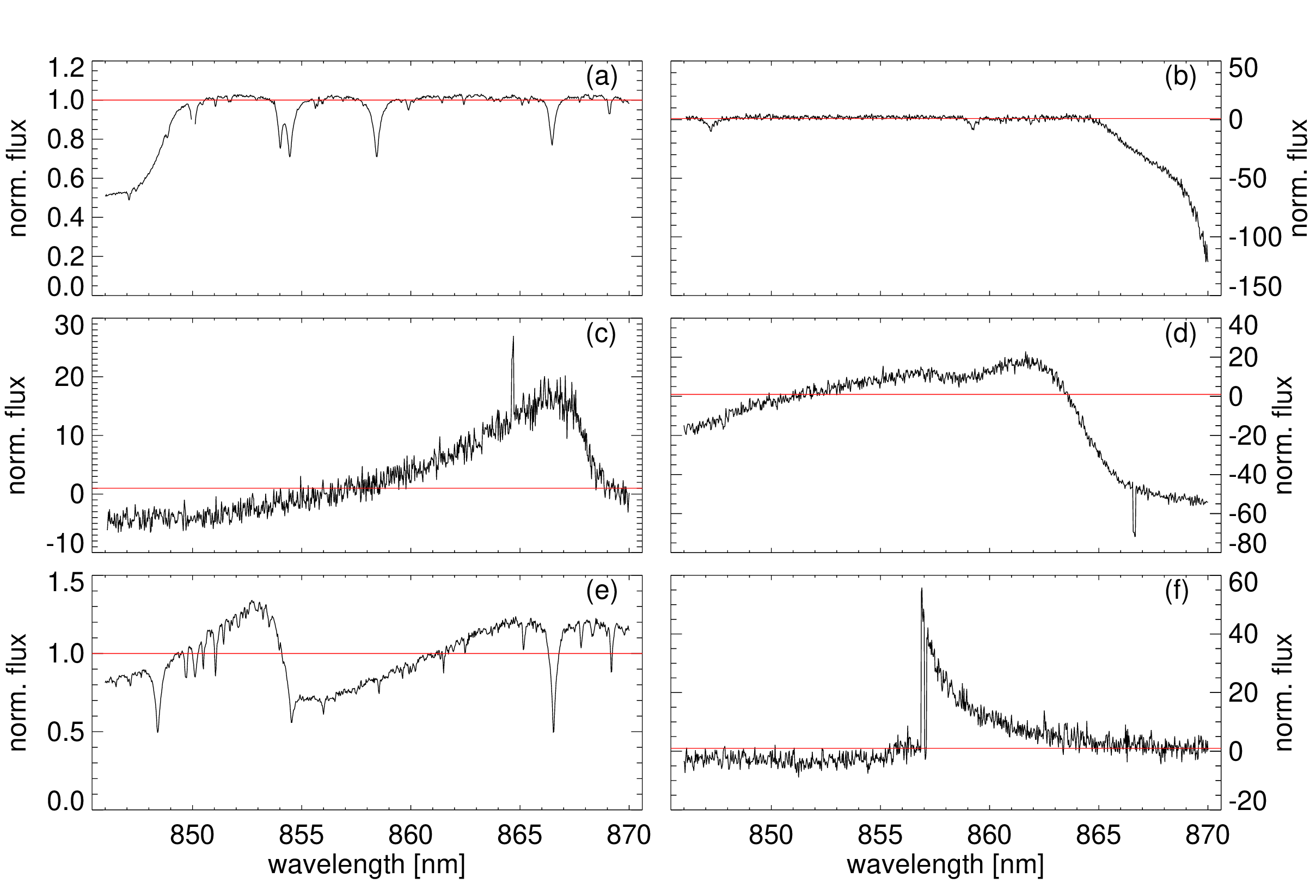}
\vspace{0pt}%
\caption{Examples of spectra with artefacts. Panels (a) and (b) show wings due to contamination by a nearby source, 
	panel (f) shows a strong cosmic ray followed by a charge transfer inefficiency (CTI) tail.
	The exact cause of what is seen in panels (c), (d), and (e) is not known.}
\label{fig examples artefacts}
	\end{minipage}%
	\hfill
	\begin{minipage}[b]{0.49\textwidth}
	\end{minipage}
\end{figure}

\section{Coincidence of spectral lines}
\label{section a second factor}

\begin{figure}[h!]
	\centering
	\begin{minipage}[t]{0.49\textwidth}
		One factor that contributes to the presence of high-RV stars in the flagged data is the
		coincidence of the red-most Calcium line with another strong line for velocity shifts of  
		$\pm$~450 and $\pm$~930~$\mathrm{km\,s^{-1}}$. This is shown in Fig.~\ref{fig ccf distance 2 highest peaks}. The presence of noise in
		the spectrum can result in the main peak of the cross-correlation function being missed, and the second highest peak being chosen.
		The measured RV in that case will be off by $\pm$~450 or $\pm$~930 $\mathrm{km\,s^{-1}}$.
		The example shown in Fig.~\ref{fig ccf distance 2 highest peaks} is for a medium $T_{\rm eff}$. For cooler and hotter $T_{\rm eff}$
		the effect is less pronounced and/or occurs at other velocity shifts. However, in the \textit{Gaia} RVS data, the fraction of stars with a medium $T_{\rm eff}$
		is dominant, which makes the $\pm$~450 and $\pm$~930 $\mathrm{km\,s^{-1}}$ offsets prominent. In the density plot of 
		Fig.~\ref{fig valid vs all} (right panel) the effect is responsible for the horizontal stripe seen at $+450$ $\mathrm{km\,s^{-1}}$
		in the $G_{\rm RVS} = 10 - 12$ range.
	\end{minipage}%
\hfill
	\begin{minipage}[t]{0.49\textwidth}
	\vspace{-10pt}
	\includegraphics[width=\linewidth]{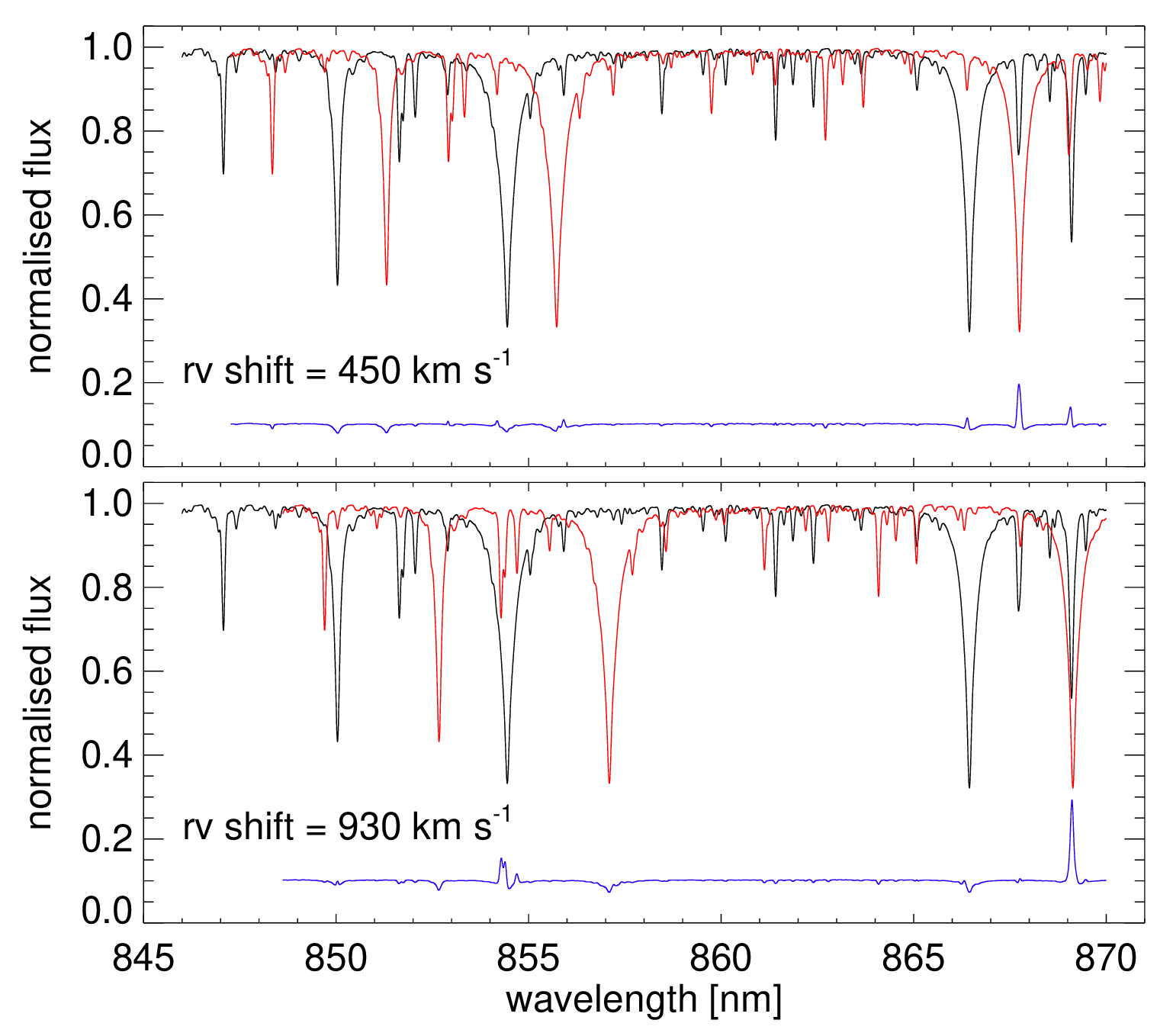}
			\vspace{0pt}
	\caption{Coincidence of the red-most Calcium line with another strong line for velocity shifts of  
		450 $\mathrm{km\,s^{-1}}$ (top panel) and 930 $\mathrm{km\,s^{-1}}$ (bottom panel). The template spectrum at rest is shown in black and the velocity shifted one in red. The blue curves at the bottom of each panel give the relative contribution to the cross-correlation function at each wavelength
		for the given velocity shift. 
		The template is derived from a synthetic spectrum with parameters $T_{\rm eff} = 4500$~K, $\log g=4.5$, and $[{\rm Fe/H}]=0.0$ that was convolved with a Gaussian instrumental profile appropriate for the RVS instrument (resolving power $R=11\,500$).
		This plot is based on a synthetic spectrum to show the principle of the shifts that may occur. For observed data,
		the shifts will occur only for the fainter sources (see Fig.~\ref{fig valid vs all}, right panel).}
	\label{fig ccf distance 2 highest peaks}
\end{minipage}%
\end{figure}

\clearpage

\section{Combining faint-star spectra}

\begin{figure}[h!]
	\centering
	\begin{minipage}[t]{0.49\textwidth}
		Fig.~\ref{fig many spectra} shows the combination of 
		fluxes of 13\,692\,078 epoch spectra of 639\,181 randomly selected faint sources.
		We can detect not only the Calcium triplet lines, but also many fainter lines.
	\end{minipage}%
	\hfill
	\begin{minipage}[t]{0.49\textwidth}
		\vspace{-10pt}
		\includegraphics[width=\linewidth]{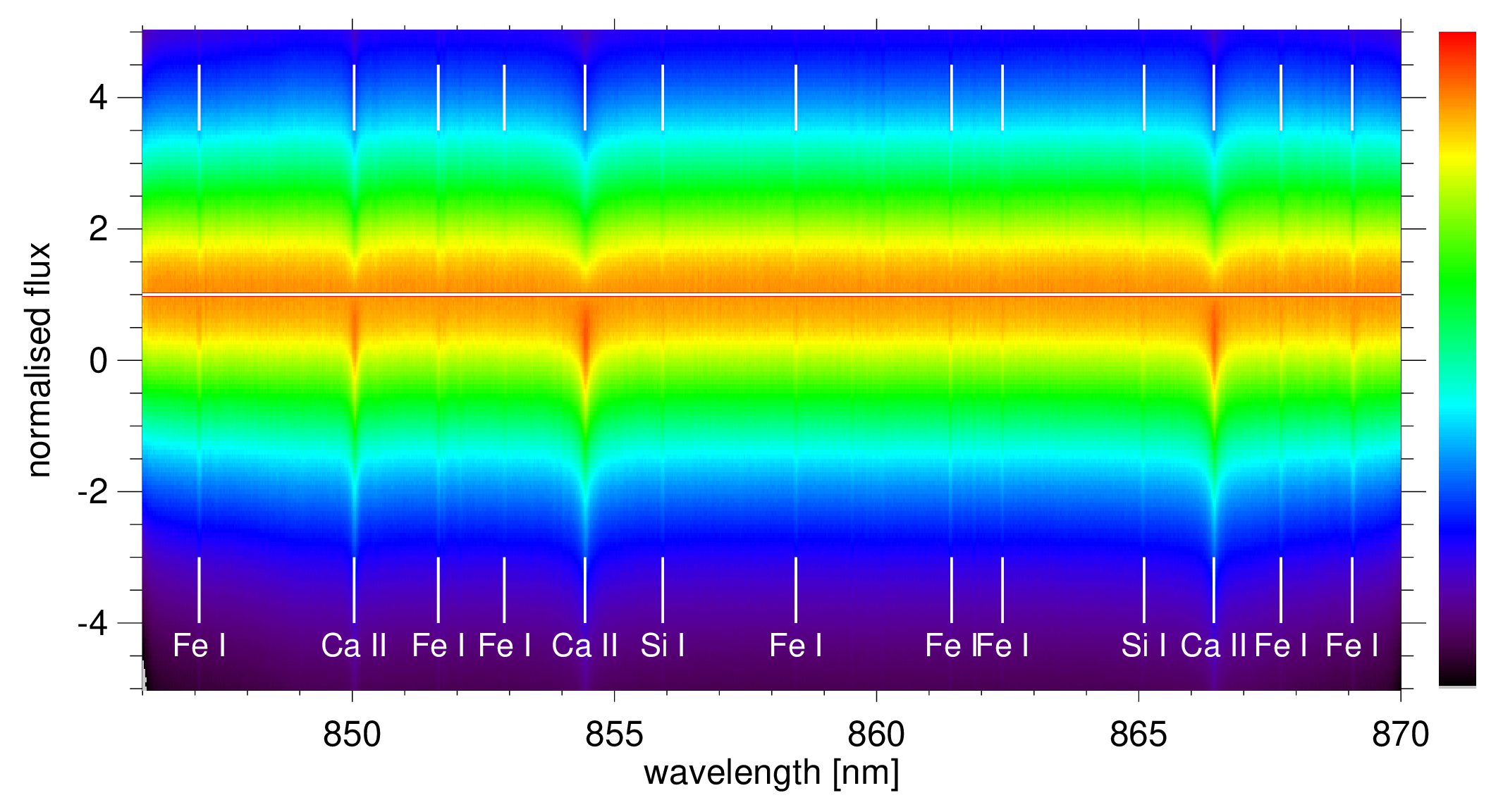}
		\vspace{0pt}
		\caption{Combined faint spectra allow even faint spectral lines (labelled at the bottom) to be detected. 
			The continuum level is indicated with the white line. The bin size is 0.025 nm in wavelength and 0.067 in flux. The colour scale is linear.}
		\label{fig many spectra}
	\end{minipage}%
\end{figure}

\FloatBarrier

\section{Monte Carlo error bar}
\label{section Monte Carlo}

\noindent
\begin{figure}[h!]
	\centering
	\begin{minipage}[t]{0.49\textwidth}
		\setlength{\parindent}{15pt}
		\noindent
The archive also lists the \linktorv{rvs_epoch_parameters_single}{radial_velocity_mc_error}. 
This should be considered as an alternative estimate of the uncertainty on the RV.
The value for each transit was determined by interpolating in a pre-calculated table.
This table was constructed by simulating 1000 spectra for each of many combinations of template parameters, vbroad, and magnitude. 
Each spectrum was assigned a randomly chosen radial velocity.
The spectra were processed by the STA pipeline and the 1000 offsets from the correct RV were determined. 
Half the range between the 15 and 85 percentiles of these offsets then defines the Monte Carlo error.

To interpolate in the table, the flux of the star (as can be derived from \linktoall{all_source_rvs}{external_apparent_grvs}) 
is not relevant, but only the noise on the flux is important. 
We therefore introduced a noise-equivalent flux, which is the flux the star would have on a zero background 
with the same S/N as the S/N of the observed star on the observed background.
We can convert this noise-equivalent flux into a noise-equivalent magnitude, which is the magnitude we used for the interpolation.

Fig.~\ref{fig bright monte carlo} compares the Monte Carlo uncertainty to the intrinsic one (\linktorv{rvs_epoch_parameters_single}{radial_velocity_error}). There
is overall good agreement between the two measures of uncertainty. The intrinsic uncertainty shows a cut-off at low values,
which is not present in the Monte Carlo ones.
This is due to the constant term in the 
correction  
we applied to the intrinsic uncertainties (Sect.~\ref{section rv and rverror corrections}), which functions as a floor value.
	\end{minipage}%
	\hfill
	\begin{minipage}[t]{0.49\textwidth}
		\vspace{-15pt}
		\includegraphics[width=\linewidth]{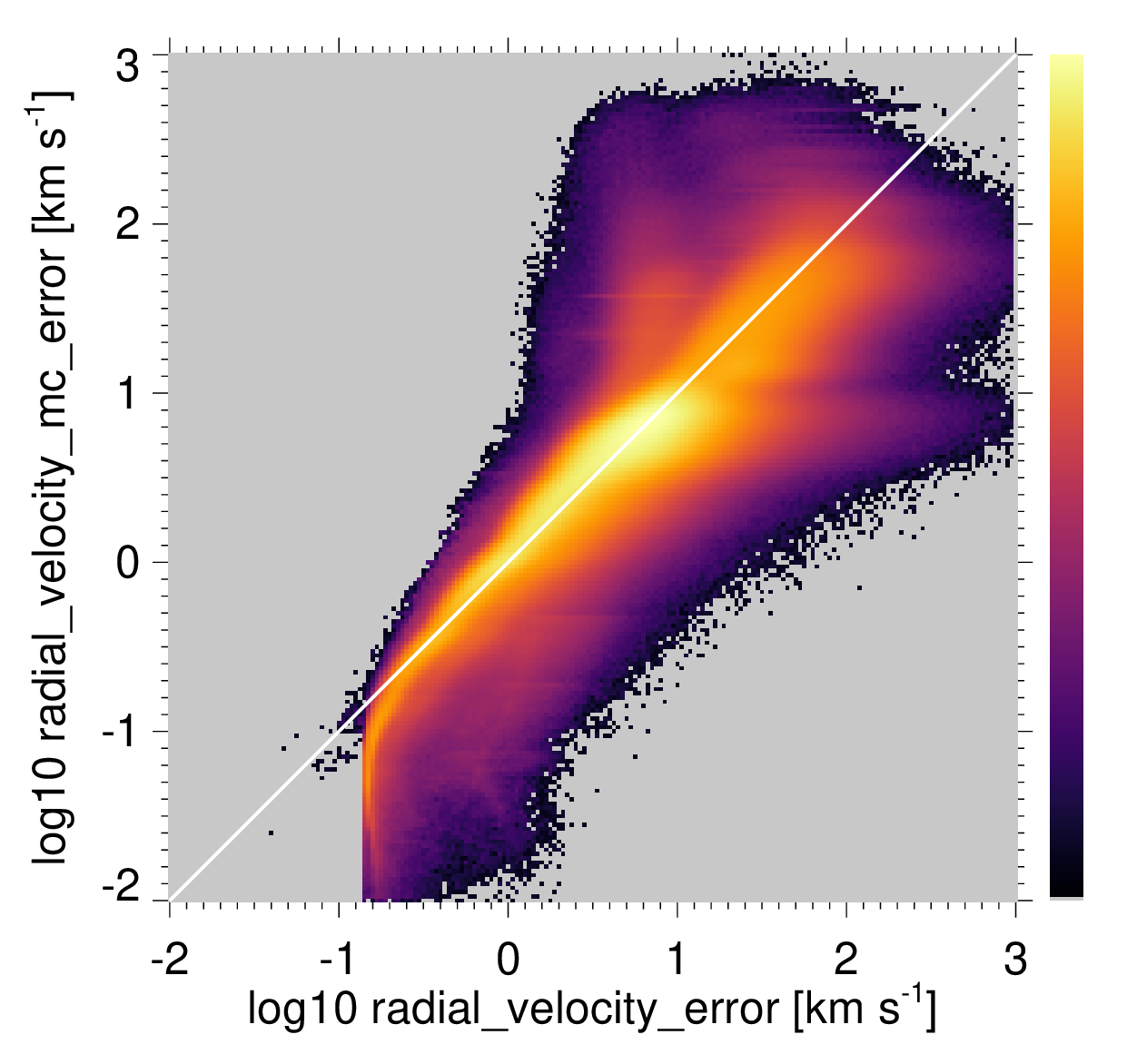}
		\vspace{0pt}
		\caption{Comparison between the Monte Carlo error bar (\linktorvh{rvs_epoch_parameters_single}{radial_velocity_mc_error}{radial\-_velocity\-_mc\-_error}) and \linktorv{rvs_epoch_parameters_single}{radial_velocity_error}. The white line shows the diagonal. The bin size is 0.025 in both x and y axes. The colour scale is logarithmic.}
		\label{fig bright monte carlo}
	\end{minipage}%
\end{figure}

\clearpage
\onecolumn
\section{Archive columns}

Table~\ref{table archive columns} lists the \textit{Gaia} DR4 archive columns mentioned in this paper.

\begin{longtable}{llllll}

	\caption{\label{table archive columns}\textit{Gaia} DR4 archive columns mentioned in this paper.}\\
	\hline\hline
	
	\rule{0pt}{12pt} & Table/column & Comment & Unit \\
	\hline
	\endfirsthead
	\caption{continued.}\\
	\hline\hline
	\rule{0pt}{12pt} & Table/column & Comment & Unit \\
	\hline
	\endhead
	\hline
	\endfoot
	
\multicolumn{2}{l}{{{\linktogaiatable{gaia_source}}} and {{\linktoalltable{all_source_rvs}}}} & & \\
& \linktoall{all_source_rvs}{external_apparent_grvs} & apparent $G_{\rm RVS}$ obtained from non-RVS data & mag \\
& \linktoall{all_source_rvs}{fraction_double_lined} & ratio of occurrences of multiple components in radial velocity \\
& \linktoall{all_source_rvs}{rv_invalid_reason} & the reason why the radial velocity is set as invalid & \\
& \linktoall{all_source_rvs}{rv_assumed_sb2} & the star is assumed to be an SB2 & \\
\multicolumn{2}{l}{{\linktoalltable{all_source_rvs}}} & & \\
& \linktoall{all_source_rvs}{source_id} & source identifier \\
& \linktoall{all_source_rvs}{fraction_emission_lines} & ratio of occurrences of emission lines \\
& \linktoall{all_source_rvs}{grvs_mag_invalid_reason} & the reason why the $G_{\rm RVS}$ magnitude is set as invalid \\
& \linktoall{all_source_rvs}{redetermine_ap_hot_stars} & are the template atmospheric parameters redetermined? & \\
& \linktoall{all_source_rvs}{rv_atm_param_origin} & origin of the atmospheric parameters associated with the template & \\
& \linktoall{all_source_rvs}{rv_atm_param_star_teff} & $T_{\rm eff}$ associated with the star & K \\
& \linktoall{all_source_rvs}{rv_atm_param_star_logg} & log $g$ associated with the star & log(cm\,s$^{-2}$) \\
& \linktoall{all_source_rvs}{rv_atm_param_star_fe_h} & [Fe/H] associated with the star & dex \\
& \linktoall{all_source_rvs}{rv_template_teff} & $T_{\rm eff}$ of the template used to compute the radial velocity & K \\
& \linktoall{all_source_rvs}{rv_template_logg} & log $g$ of the template used to compute the radial velocity & log(cm\,s$^{-2}$) \\
& \linktoall{all_source_rvs}{rv_template_fe_h} & [Fe/H] of the template used to compute the radial velocity & dex \\
& \linktoall{all_source_rvs}{rv_single_method_used} & method used to obtain the radial velocity for the single star model \\
& \linktoall{all_source_rvs}{rv_std_dev} & standard deviation of the RV time series & km\,s$^{-1}$ \\
& \linktoall{all_source_rvs}{rv_expected_sig_to_noise} & expected signal to noise in the spectrum used to obtain radial velocity & \\
& \linktoall{all_source_rvs}{scan_angle_signal_significance} & significance of the scan angle fit \\
& \linktoall{all_source_rvs}{vbroad_invalid_reason} & the reason why vbroad is set as invalid & \\
\multicolumn{2}{l}{{\linktoalltable{all_source_flags}}} \\
& \linktoall{all_source_flags}{has_epoch_rv} & flag indicating the availability of epoch radial velocity \\
& \linktoall{all_source_flags}{has_epoch_rvs} & flag indicating the availability of epoch RVS spectrum \\
\multicolumn{2}{l}{{\linktoalltable{all_source_astrometry}}} \\
& \linktoall{all_source_astrometry}{source_id} & source identifier \\
\multicolumn{2}{l}{{\linktorvtable{rvs_transit_description}}} \\
& \linktorv{rvs_transit_description}{ccd_invalid_reason} & why the CCD observation is invalid \\
& \linktorv{rvs_transit_description}{ccd_status} & the status of the CCD observation \\
\multicolumn{2}{l}{{\linktorvtable{rvs_epoch_spectrum}}} \\
& \linktorv{rvs_epoch_spectrum}{flux} & array of fluxes \\
& \linktorv{rvs_epoch_spectrum}{flux_error} & array of uncertainties in flux \\
& \linktorv{rvs_epoch_spectrum}{obs_time_rv} & observing time Barycentric JD in TCB $-$ 2 455 197.5 & day \\
& \linktorv{rvs_epoch_spectrum}{combined_ccds} & number of combined CCD spectra \\
& \linktorv{rvs_epoch_spectrum}{deblended_ccds} & number of deblended CCD spectra \\
& \linktorv{rvs_epoch_spectrum}{index} & index in the array of fluxes \\
& \linktorv{rvs_epoch_spectrum}{combined_ccd_in_index} & number of combined CCDs in index \\
& \linktorv{rvs_epoch_spectrum}{is_contaminated} & true if this spectrum is contaminated \\
& \linktorv{rvs_epoch_spectrum}{normalisation_method} & the method used for normalisation \\
\multicolumn{2}{l}{{\linktorvtable{rvs_epoch_parameters_single}}} \\
& \linktorv{rvs_epoch_parameters_single}{source_id} & source identifier & \\
& \linktorv{rvs_epoch_parameters_single}{transit_id} & transit identifier & \\
& \linktorv{rvs_epoch_parameters_single}{radial_velocity} & radial velocity in the barycentric frame & km\,s$^{-1}$ \\
& \linktorv{rvs_epoch_parameters_single}{radial_velocity_error} & radial velocity error & km\,s$^{-1}$ \\
& \linktorv{rvs_epoch_parameters_single}{raw_radial_velocity_error} & uncorrected radial velocity error & km\,s$^{-1}$ \\
& \linktorv{rvs_epoch_parameters_single}{obs_time_rv} & observing time Barycentric JD in TCB $-$ 2 455 197.5 & day \\
& \linktorv{rvs_epoch_parameters_single}{rv_invalid_reason} & the reason why the radial velocity is set as invalid & \\
& \linktorv{rvs_epoch_parameters_single}{grvs_mag} & epoch $G_{\rm RVS}$ magnitude of the system & mag \\
& \linktorv{rvs_epoch_parameters_single}{grvs_invalid_reason} & the reason why the $G_{\rm RVS}$ magnitude is set as invalid \\
& \linktorv{rvs_epoch_parameters_single}{vbroad} & spectral line broadening & km\,s$^{-1}$ \\
& \linktorv{rvs_epoch_parameters_single}{vbroad_invalid_reason} & the reason why the spectral line broadening is set as invalid & \\
& \linktorv{rvs_epoch_parameters_single}{emission_lines} & flag for emission lines & \\
& \linktorv{rvs_epoch_parameters_single}{els_probability} & probability of having emission lines & \\
& \linktorv{rvs_epoch_parameters_single}{expected_sig_to_noise} & the signal to noise expected & \\
& \linktorv{rvs_epoch_parameters_single}{rv_systematic_corr} & the correction applied to the radial velocity & km\,s$^{-1}$ \\
& \linktorv{rvs_epoch_parameters_single}{rv_outlier_condition} & condition for radial velocity to be an outlier in the time series & \\
& \linktorv{rvs_epoch_parameters_single}{rv_outlier_probability} & probability for radial velocity to be an outlier & \\
& \linktorv{rvs_epoch_parameters_single}{rv_assumed_sb2} & flag for transits of stars assumed SB2 & \\
& \linktorv{rvs_epoch_parameters_single}{radial_velocity_status} & status of the radial velocity & \\
& \linktorv{rvs_epoch_parameters_single}{radial_velocity_mc_error} & Monte Carlo error on spectroscopic radial velocity & km\,s$^{-1}$ \\
& \linktorv{rvs_epoch_parameters_single}{outlier_status} & outlier status of this transit & \\
\multicolumn{2}{l}{{\linktorvtable{rvs_epoch_parameters_double}}} \\
& \linktorv{rvs_epoch_parameters_double}{source_id} & source identifier & \\
& \linktorv{rvs_epoch_parameters_double}{transit_id} & transit identifier & \\
& \linktorv{rvs_epoch_parameters_double}{rv_validity_flag_primary} & radial velocity validity flag for the primary & \\
& \linktorv{rvs_epoch_parameters_double}{rv_validity_flag_secondary} & radial velocity validity flag for the secondary & \\
& \linktorv{rvs_epoch_parameters_double}{obs_time_rv} & observing time Barycentric JD in TCB $-$ 2 455 197.5 & day \\
& \linktorv{rvs_epoch_parameters_double}{rv_assumed_sb2} & flag for transits of stars assumed SB2 & \\
& \linktorv{rvs_epoch_parameters_double}{rv_systematic_corr} & the correction applied to the radial velocity & km\,s$^{-1}$ \\
& \linktorv{rvs_epoch_parameters_double}{expected_sig_to_noise} & the signal to noise expected & \\
& \linktorv{rvs_epoch_parameters_double}{els_probability} & probability of having emission lines & \\
\hline
\end{longtable}

\end{appendix}

\end{document}